\documentclass[10pt,final,journal]{IEEEtran}
\IEEEoverridecommandlockouts
\usepackage{cite}

\usepackage{amsmath,amssymb,amsfonts,bm}
\usepackage{amsthm}

\usepackage{algorithmic}
\usepackage{graphicx}
\usepackage{textcomp}
 \usepackage[monochrome]{xcolor}
\usepackage{bbold}
\usepackage{mwe}
\usepackage{paralist}

\newcommand{\ql}[1]{\textcolor{blue}{#1}}
 \renewcommand{\ql}[1]{#1}

\DeclareMathOperator{\Tr}{Tr}
\usepackage[ruled,vlined]{algorithm2e}
\usepackage{array}
\usepackage{booktabs}

\usepackage{multirow}
\def\BibTeX{{\rm B\kern-.05em{\sc i\kern-.025em b}\kern-.08em
    T\kern-.1667em\lower.7ex\hbox{E}\kern-.125emX}}

\begin{document}

\title{
Scalable Multi-object Tracking with STARS:  \\
A Structured Trans-dimensional Rao-Blackwellised Gibbs Sampler 
}

\author{Qing~Li,~\IEEEmembership{Member,~IEEE}, Runze~Gan,~\IEEEmembership{Member,~IEEE}, Sara Wade, 
Víctor Elvira,~\IEEEmembership{Senior Member,~IEEE}
and Simon~J.~Godsill,~\IEEEmembership{Fellow,~IEEE} 
\thanks{
Q. Li, S. Wade, and V. Elvira are with the School of Mathematics, University of Edinburgh, U.K.(e-mail: {qli10, sara.wade, victor.elvira}@ed.ac.uk). V.~Elvira is also with the Basque Centre for Applied Mathematics (BCAM), Spain. R. Gan is with the School of Engineering, University of Edinburgh, U.K.(e-mail: rgan@ed.ac.uk).
S. J. Godsill is with the Department of Engineering, University of Cambridge, U.K. (e-mail: sjg30@cam.ac.uk).
Q. Li and S.Wade were supported by the Engineering and Physical Sciences Research Council (EPSRC), grant no. EP/Y028783/1. The work of V.~Elvira is supported by PR-FTIP-00127 funded by the Advanced Research + Invention Agency (ARIA) and Grant PATR2025-163300 funded by MICIU/AEI/10.13039/501100011033.
}%
\thanks{This work has been submitted to the
\textit{IEEE Transactions on Signal Processing}
for possible publication. Copyright may be transferred
without notice, after which this version may no longer
be accessible.}
}

\markboth{Preprint, December 2026}
{Preprint, December 2026}

\maketitle
% \begingroup\renewcommand\thefootnote{\textsection}

\begin{abstract}
This paper proposes STARS, a structured trans-dimensional Rao-Blackwellised Gibbs sampler for joint multi-object detection and tracking in clutter under a non-homogeneous Poisson process measurement model.
We formulate multi-object tracking directly in a variable-dimensional state space and perform Bayesian inference over object number, kinematic states, extents, and data associations without pre-specifying a maximum object count. STARS embeds reversible jump Markov chain Monte Carlo (RJMCMC) moves within a sequential blocked Gibbs sampler that restricts RJMCMC to a reduced conditional space for more effective trans-dimensional exploration. In particular, it departs from standard RJMCMC by decoupling the strong dependencies between cardinality changes and state estimation into more tractable conditional updates.
Computational efficiency is further enhanced by problem-informed proposals and early termination of rejected RJMCMC moves, and by a non-collapsed Rao-Blackwellisation that preserves a parallelisable structure. To improve scalability in high-cardinality regimes, we introduce a partition approximation that improves sampling efficiency under limited computational budgets. Results show that the proposed methods compare favourably with existing trackers in challenging cluttered scenarios, offering strong tracking performance at competitive computational cost. 
A real maritime radar dataset further illustrates the practical applicability of the proposed framework for joint estimation of interacting vessel trajectories and shapes in the presence of non-uniform clutter.
\end{abstract}


\section{Introduction} \label{sec:intro}
Multi-object tracking requires jointly inferring the time-varying number of objects, their trajectories, and data associations from measurements corrupted by heavy clutter and missed detections. 
The problem is particularly challenging for extended objects, where high-resolution sensors (e.g. radar and lidar) produce multiple detections per object, leading to highly ambiguous data associations and multimodal posteriors over both cardinality and kinematic states.

A widely adopted measurement model for extended objects is the non-homogeneous Poisson process (NHPP) introduced in \cite{gilholm2005poisson}, in which each object generates a Poisson-distributed number of measurements. This NHPP model has been employed by many extended target trackers, including \cite{granstrom2012estimation,gan2022variational,feldmann2010tracking,granstrom2019poisson,meyer2021scalable,li2022scalable}. Notably, \cite{gilholm2005poisson} proposed an association-free tracker based on particle filtering; however, it does not address the problem of object detection or birth-death modelling.

Classical approaches to joint detection and tracking often rely on statistical tests \cite{bar1995multitarget,hue2002tracking}. While effective in simple settings, such methods typically make hard decisions and can be unreliable in heavy clutter, leading to irreversible missed detections or false tracks. More recently, random finite set (RFS) methods, including the probability hypothesis density (PHD) filter \cite{mahler2003multitarget} and the Poisson multi-Bernoulli mixture (PMBM) filter \cite{garcia2018poisson}, have introduced Bayesian RFS filtering for tracking an unknown and time-varying number of objects. While these methods offer theoretical Bayesian filtering formulations, practical implementations typically require heuristic designs, such as Gaussian mixture approximations \cite{vo2006gaussian} or explicit hypothesis management strategies \cite{garcia2018poisson} to remain computationally tractable. In \cite{granstrom2019poisson}, PMBM was reported to achieve strong performance relative to other RFS-based trackers.
However, the computational burden increases substantially for extended-target variants of the above RFS methods. Thus, a series of more efficient implementations were proposed, including limiting the partition number in extended-target PHD filters \cite{granstrom2012extended}, Poisson multi-Bernoulli (PMB) approximations of the PMBM filter \cite{garcia2021poisson}, and measurement clustering strategies to control the growth of global hypotheses\cite{granstrom2019poisson}. Nonetheless, in challenging scenes with high target density and heavy clutter, these approximations can lead to degraded performance of PMBM trackers \cite{meyer2018message,gan2025pivot}.

An alternative line of work consists of vector-based Bayesian methods that directly infer the joint posterior distribution over the object number and object states, typically through an existence vector representation to model object birth and death processes \cite{musicki1994integrated}. Within this framework, a range of inference strategies has been explored, including message passing \cite{meyer2018message,meyer2021scalable}, variational inference \cite{gan2022variational,gan2024variational,gan2025pivot,gan2026pivot}, and Monte Carlo sampling techniques \cite{septier2009mcmc,ng2007multitarget,sarkka2007rao}, many of which have shown strong performance for point objects in scenarios with a small number of objects and moderate clutter. For example, particle filter (PF) implementations have been designed for tracking an unknown number of point objects \cite{ng2007multitarget,sarkka2007rao}. Moreover, \cite{meyer2018message} developed a sum-product algorithm (SPA) tracker with improved tracking accuracy and scalability compared to PMBM in point-target settings.

However, extending these approaches \cite{ng2007multitarget,sarkka2007rao,septier2009mcmc,meyer2018message} to extended-target tracking and large-scale scenarios with heavy clutter introduces substantial challenges. In \cite{meyer2021scalable}, an approximate PF-based implementation of the SPA in \cite{meyer2018message} was proposed for extended targets, but both its accuracy and speed degrade significantly in dense scenes with massive numbers of measurements, particularly when the particle size is constrained by computational limits \cite{li2023scalable,gan2025pivot}. Similarly, methods with PF-based implementations, such as \cite{ng2007multitarget,sarkka2007rao}, suffer from the degradation of PF in high-dimensional state spaces. 
Thus, in \cite{septier2009mcmc} a sequential Markov chain Monte Carlo (MCMC) algorithm was developed that alleviates the dimensionality issues of PF and avoids explicit data association by exploiting the NHPP measurement likelihood in \cite{gilholm2005poisson}. However, it remains inefficient since it is not amenable to Rao-Blackwellisation in linear Gaussian models, and the sampling steps cannot be parallelised as in \cite{li2023adaptive}. 
Under the NHPP measurement model, several high-performance variational inference-based extended target trackers have been developed, demonstrating notable gains in both tracking accuracy and speed \cite{gan2022variational,gan2025pivot}.
However, such approaches adopt mean-field variational approximations and therefore do not, in general, converge to the full Bayesian posterior, unlike sampling-based methods. Thus, a scalable sequential MCMC sampler was proposed in \cite{li2023adaptive}, which achieves improved tracking accuracy in dense scenes compared to PMBM \cite{granstrom2019poisson} and SPA-based trackers \cite{meyer2021scalable}, while remaining computationally efficient and Bayesian-optimal. Nevertheless, the method in \cite{li2023adaptive} is restricted to tracking a fixed number of objects over time.

Originally introduced in \cite{green1995reversible} for Bayesian model selection, reversible jump MCMC (RJMCMC) provides a principled sampling framework for inference in variable-dimension state spaces \cite{green1995reversible,godsill2001relationship} and is therefore well suited to problems involving tracking an unknown and time-varying number of objects. 
RJMCMC has been applied to multi-object tracking in \cite{khan2005mcmc}, though it does not consider the data association problem that arises in multi-object tracking in cluttered environments, and is limited to point-target settings with at most one measurement per object. Moreover, the sampler in \cite{khan2005mcmc} relies on local single-target RJMCMC moves and detector-driven birth proposals, leading to slow mixing and requiring thousands of iterations per frame for moderate object numbers. Thus, it suffers from poor scalability with increasing object cardinality.
Recently, our earlier conference paper \cite{li2023scalable} introduced a scalable sequential RJMCMC sampler for joint detection and tracking of an unknown and time-varying number of objects, as an extension to the fixed number version of \cite{li2023adaptive}. However, this work was constrained by a simplified birth-death model that allows at most one object to be added or removed at each time step, which limits its utility in dynamic environments with high object turnover.

\vspace{-0.8em}
\subsection{Contributions}
Motivated by these limitations, we propose {STARS}, a structured trans-dimensional Rao-Blackwellised Gibbs sampler that targets the joint posterior over object cardinality, states, and data associations in clutter.
Our contributions are as follows.

\paragraph*{Modelling framework}
We formulate multi-object tracking directly in a variable-dimensional state space, thereby avoiding fixed-length existence-vector representations (e.g., \cite{septier2009mcmc}) that require a pre-specified maximum number of objects and inference over inactive components. In addition, STARS allows multiple birth and death events within a single time frame, generalising the model in \cite{li2023scalable}, which restricts cardinality changes to at most one per time step. This provides a more flexible and realistic modelling framework  for high-density scenarios with frequent object turnover.

Moreover, instead of encoding trajectory histories through death indicators as in \cite{li2023scalable}, STARS assigns each object a persistent label to maintain identity uniqueness over time. 
This labelling also facilitates structured sampling and simplifies post-processing including trajectory extraction and per-object posterior uncertainty quantification.

\paragraph*{Inference methodology}
We develop STARS for sequential Bayesian inference, which, to the best of our knowledge, is the first method to embed RJMCMC within a blocked Gibbs scheme for sequential multi-object tracking tasks. 
The motivation is that the strong posterior coupling between historical trajectories and current latent variables makes vanilla RJMCMC difficult to apply effectively in sequential tracking under complex cardinality dynamics. In particular, joint independent Metropolis-Hastings (IMH) proposals \cite{li2023scalable} tend to miss high-posterior regions and suffer from low acceptance rates, while local reversible-jump proposals tied to previous samples can be incompatible with the sampled history and mix poorly.

To address this, STARS adopts a blocked Gibbs construction that decomposes these strong dependencies into more tractable conditional updates.
This design restricts RJMCMC to a reduced conditional space, thereby enabling more effective trans-dimensional exploration. Specifically, each RJMCMC move adds or removes at most one object to improve acceptance rates, while the inner RJMCMC chain runs multiple iterations within the same frame to accommodate multiple births and deaths. In addition, the Gibbs refinement step exploits a partially overlapping block structure over object states and association variables, further improving practical sampling efficiency, particularly in extended-target settings where these components are tightly coupled.

Further, STARS provides a flexible  inference framework as its modular formulation naturally supports the inclusion of additional latent components. As one example, we develop an extension for joint shape estimation in Appendix~D, with results reported in Section~\ref{sec:shapeest}; other latent components, such as measurement rates, may be incorporated analogously.

\paragraph*{Scalability and efficiency}
A further contribution is to enable the practical deployment of sampling-based inference for real-time multi-object tracking. This is non-trivial as sampling methods offer modelling flexibility but can be computationally demanding in tracking applications. In particular, we develop STARS-based trackers that explicitly balance estimation accuracy and computational efficiency in the following ways.

\begin{itemize}
\item We enable early termination of rejected RJMCMC moves before sampling the full set of latent variables, thus reducing computational cost.
Specifically, expensive association sampling is performed only after accepted RJMCMC moves. This is enabled by exploiting the partial analytic structure  \cite{godsill2001relationship}, under which the association-dependent terms cancel in the acceptance ratio.

\item We design Gaussian-mixture birth proposals that guide proposed births towards high-probability regions while exploring multiple competing birth hypotheses, thereby improving the efficiency of the RJMCMC birth moves. By contrast, IMH proposals e.g., in \cite{li2023scalable} may require larger sample sizes under complex birth-death dynamics.

\item We adopt a partially parallelisable Rao-Blackwellisation (RB) strategy that retains the variance-reduction benefits of RB without requiring expensive marginal likelihood evaluations (e.g., Section~IV of \cite{li2023adaptive}).
\item For high-cardinality scenarios involving hundreds of objects (e.g., Section~\ref{sec:result partition}), we introduce a partition-based approximation of STARS, termed STARSP, which approximates the joint retained-particle representation by a product of empirical per-label marginals. This enables independent sampling across labels and improves sampling efficiency under limited computational budgets.
\end{itemize}
In the simulated scenarios, STARS compares favourably with state-of-the-art methods, including PMBM and SPA-based trackers, across a range of simple to challenging cases with varying clutter levels and object cardinalities. \ql{We also compare different proposal mechanisms and sampling structures to assess the benefits of the informed birth proposal and blocked sampling structure, and provide a sensitivity analysis of the main sampling parameter to characterise the mixing behaviour.} Moreover, we show that STARSP provides additional gains over STARS in high-density settings with fewer samples, highlighting its practical value for scalable multi-object tracking.

\vspace{-0.5em}
\subsection{Outline}
The remainder of the paper is organised as follows. Section~II introduces the system model and formulates the tracking task. Section~III presents the Rao-Blackwellised scheme and corresponding target posterior. Section~IV describes STARS, including the blocked Gibbs sampler structure, the implementation of each update, and the proposal design and acceptance ratios for the RJMCMC moves. Section~V introduces the STARSP approximation for high-cardinality settings. Section~VI presents results. Section VII concludes the paper.

\section{A General System Model for Tracking an Unknown Number of Objects in Clutter} \label{sec:PoissonModel}
\subsection{Definition of the Joint Target Posterior Distribution}
This paper considers tracking an unknown and time-varying number of objects in clutter. 
We represent the multi-object state at time step $n$ by a variable-dimension vector $X_{n}=[X_{n,1}^{\top},...,X_{n,K_n}^{\top}]^{\top}$, where $K_n$ denotes the number of objects, and each individual latent object state $X_{n,k}$, $k=1,...,K_n$ is a vector that contains parameters such as the position and the velocity of the object. 
To facilitate tracking and preserve object identity over time, we associate each object state $X_{n,k}$, $k=1,...,K_n$ with a latent label $L_{n,k}$. 
{\color{black}
Let $L_n=\{L_{n,1},\ldots,L_{n,K_n}\}$ denote the label set
at time $n$. For its vector representation, labels are arranged in a fixed order, first by birth time and then by birth index, and the components of $X_n$ follow the same order.
Thus, $L_{n,k}$ identifies the object represented by $X_{n,k}$.
This ordering is a deterministic representation of the labelled
state and is not an additional random variable. The pair $(L_n,X_n)$ forms the joint multi-object state at time $n$.
}

The evolution of the label set \( L_n \) from time step \( n-1 \) to \( n \) naturally encodes both birth and death events of objects. Specifically, whenever an object is born at time step $n$, it is assigned a unique label of the form $(n,i_b)$, 
where $i_b \in \mathbb{N}$ is a distinct birth index that ensures no two objects born at time $n$ share the same label. The object retains this label until it dies. 
At each time step, the label set is $L_n = L_n^{\text{s}} \cup L_n^{\text{b}}$, where $L_n^{\text{s}}$ contains labels of survival objects from the previous time step $n-1$ and $L_n^{\text{b}}$ are labels of new-born objects. The  sets and corresponding cardinalities are defined as
% \vspace{-0.5em}
\begin{equation}\label{eq:label system}
\begin{aligned}
&L_n^{\text{s}} = L_n \cap L_{n-1}, \quad \text{(surviving labels)}, \\
&L_n^{\text{b}} = L_n \setminus L_{n-1}, \quad \text{(new birth labels)},
\\
 &   L_{n}^{\text{d}} = L_{n-1} \setminus L_n, \quad \text{(death labels)},\\
&S_n = |L_n^{\text{s}}|,\quad B_n = |L_n^{\text{b}}|, \quad D_n = |L_{n}^{\text{d}}|. 
\end{aligned}
\end{equation}
where $|\cdot|$ indicates cardinality, and the total number of objects at time \( n \) is $K_n = |L_n| = S_n + B_n$.
For example, suppose at time step \(n=1\) we have two new objects with labels \(L_1 = \{(1,1),(1,2)\}\). At time step \(n=2\), assume object \((1,2)\) dies and a new object \((2,1)\) is born, so \(L_2 = \{(1,1),(2,1)\}\). In this case,
\(L_2^{\text{s}} = \{(1,1)\}\), \(L_2^{\text{b}} = \{(2,1)\}\), and \(L_2^{\text{d}} = \{(1,2)\}\), yielding
\(S_2 = 1\), \(B_2 = 1\), and \(D_2 = 1\).

Let $Z_n=[Z_{n,1},...,Z_{n,M_n}]$ denote measurements received at time step $n$, where $M_n$ is the total number of measurements. 
\ql{We introduce a latent association vector \(\theta_n=[\theta_{n,1},\ldots,\theta_{n,M_n}]\) of the same length $M_n$, where \(\theta_{n,j}\) is associated specifically with measurement \(Z_{n,j}\) and indicates its unknown origin. In particular, \(\theta_{n,j}=0\) indicates that \(Z_{n,j}\) is clutter, whereas \(\theta_{n,j}=k\), \(k\in\{1,\ldots,K_n\}\), indicates that \(Z_{n,j}\) was generated by object \(k\).}
Thus, in any realisation of $\theta_n$, each measurement is associated with exactly one origin (either an object or clutter).

We formulate the problem within a Bayesian framework and aim to recursively estimate the joint posterior distribution of the multi-object state $X_n$, label $L_n$, and association $\theta_n$. The filtering posterior satisfies the following recursion, with the underlying motion and measurement models described in the subsequent sections:
\vspace{-0.5em}
\begin{align}\label{eq:full target posterior filtering pdf}
& p(X_{n},\theta_{n},  L_{n} | Z_{1:n}) \propto 
p(Z_{n}, \theta_{n} | X_{n},M_n )\\ \notag
&\qquad \times
\int p(X_{n} | X_{n-1}, L_{n},L_{n-1}) p(L_{n} | L_{n-1})\\ \notag
&\qquad\qquad \times 
  p(X_{n-1} , L_{n-1} | Z_{1:n-1}) 
\, d(X_{n-1},L_{n-1}) .%\\[-2em]\notag
\end{align}

\vspace{-1.2em}
\subsection{Variable Dimensional Dynamical Model}\label{sec:Variable Dimensional Dynamical Model}
Here, we present the form of transition density  $p(X_{n} | X_{n-1}, L_{n},L_{n-1})$ and $p(L_{n} | L_{n-1})$ in \eqref{eq:full target posterior filtering pdf}.
\subsubsection{Label set transition density}\label{sec:Label set transition density}
At time $n$, the label set $L_n=L_n^{s} \cup L_n^{b}$ is the disjoint union of newly born labels
$L_n^{b}$ and surviving labels $L_n^{s}$. We factorise the label
transition as
\vspace{-0.5em}
\begin{align}\label{eq:label transition}
P(L_n | L_{n-1})
&= P(L_n^{b}) \, P(L_n^{s} | L_{n-1}).\\[-2em]\notag
\end{align}
The prior over the birth labels $L_n^{b}$ depends on its cardinality and is proportional to a Poisson mass function in $|L_n^{b}|$:
\vspace{-0.5em}
\begin{align}\label{eq:birth-label-prior}
P(L_n^{b})
&=
\frac{e^{-\lambda_b}\lambda_b^{|L_n^{b}|}}{Z_b\,|L_n^{b}|!},\\[-2em]\notag
\end{align}
where $L_n^{b}\subseteq\{(n,1),\dots,(n,C_{\max})\}$ and $C_{\max}$ is the candidate index
set size (e.g., $C_{\max}=M_n$ \ql{or the number of birth candidates $N_b$}). $\lambda_b>0$ controls the relative prior weights, and $Z_b$ is the normalising constant given in~(50) of Appendix~A. The prior depends on $L_n^{b}$ only through $|L_n^{b}|$.

Each existing object at time \( n-1 \) survives independently with probability \( p_s \) and dies with probability \( 1 - p_s \). For any surviving subset $L_n^{s} \subseteq L_{n-1}$, the label transition is
\vspace{-0.5em}
\begin{align}\label{eq:label transition survival}
P(L_n^{\text{s}} | L_{n-1})
&=
p_s^{\,|L_n^{\text{s}}|}
\,(1-p_s)^{\,|L_{n-1}| - |L_n^{\text{s}}|}, 
%\\&=p_s^{S_n}\,(1-p_s)^{D_n}.
\\[-2em]\notag
\end{align}
where $|L_n^{\mathrm{s}}| = S_n$ and $|L_{n-1}| - |L_n^{\mathrm{s}}| = D_n$ denote the numbers of surviving and dead objects, respectively, as defined in \eqref{eq:label system}.

\subsubsection{Transdimensional state transition density}
The state transition density 
$p(X_n | X_{n-1},L_{n}, L_{n-1})$
captures the motion of both newly born and surviving objects under the label
evolution. 
\ql{For any label $\ell\in L_t$,  $X_{t,\ell}$ denotes
the state associated with label $\ell$, irrespective of its position in the vector $X_t$.}
Under the standard independence assumption across objects, the full transition density factorises according to the sets of new-born and surviving labels as
% \vspace{-0.5em}
\begin{align}
&p(X_n | X_{n-1}, L_n, L_{n-1})
= p(X_n^{b}, X_n^{s} | X_{n-1}, L_n, L_{n-1})
\notag\\
&=p(X_n^b| L_n^b)\,
  p(X_n^s| X_{n-1},L_n^s)
\notag\\
&\ql{=\Big[\prod_{\ell\in L_n^b}p_0(X_{n,\ell})\Big]
  \Big[\prod_{\ell\in L_n^s}
  p(X_{n,\ell}| X_{n-1,\ell})\Big]}.
\label{eq:transition-full-index}
\end{align}
where $X_n^b$ and $X_n^s$ contain the states of the newly born labels $L_n^b$ and surviving labels $L_n^s$, respectively, as defined in \eqref{eq:label system}.

\paragraph{Birth prior}
For each newly born label $\ell\in L_n^b$, we assume a
Gaussian birth prior:
\begin{equation}
p_0(\ql{X_{n,\ell}})
=
\mathcal N(\ql{X_{n,\ell}};\mu_b,C_b),
\label{eq:birth-index}
\end{equation}
with parameters \( \mu_b \) and \( C_b \) chosen such that the support covers the region of interest (e.g., the surveillance area or birth zone).

\paragraph{Motion  model}\label{dynamic model}
\ql{For each surviving label $\ell\in L_n^s$ in \eqref{eq:transition-full-index},  
we consider objects moving in a $D$-dimensional surveillance
area, with state 
$X_{n,\ell}=[x_{n,\ell}^{1},\dot{x}_{n,\ell}^{1},
\ldots,x_{n,\ell}^{D},\dot{x}_{n,\ell}^{D}]^\top\in\mathbb R^{2D}$}, containing position and velocity in each spatial dimension.

We adopt a linear-Gaussian dynamical model 
\vspace{-0.5em}
 \begin{align} \label{equ:cha2_ssm}
\ql{X_{n,\ell}=F X_{n-1,\ell}+w_{n,\ell},
\qquad
w_{n,\ell}\sim\mathcal N(0,P),}
 \end{align}
where $F\in \mathbb{R}^{2D \times 2D}$ is the state transition matrix (specified by the assumed motion model, e.g.\ constant velocity) and 
$w_{n,\ell}$ is Gaussian noise with known, time-invariant covariance 
$P \in \mathbb{R}^{2D \times 2D}$. 
Accordingly, the transition density at time step $n$ is \ql{$p(X_{n,\ell}| X_{n-1,\ell})
=\mathcal N(X_{n,\ell};F X_{n-1,\ell},P)$}.

\vspace{-0.5em}
\subsection{Association Prior and 
Measurement Model}\label{sec:measurement model} 
The non-homogeneous Poisson process (NHPP) in \cite{li2023adaptive} allows multiple measurements for each object.
Denote the Poisson rate by $\Lambda_n=[\Lambda_{n,0},\Lambda_{n,1},...,\Lambda_{n,K_n}]$, where $\Lambda_{n,0}$ is the clutter rate, and $\Lambda_{n,k}$ is the $k$-th object rate, $k=1,...,K_n$. 
Each object $k$ generates measurements by a NHPP with a Poisson rate $\Lambda_{n,k}$, and clutter from an independent NHPP with rate $\Lambda_{n,0}$.
The total measurement process is also a NHPP from the superposition of the conditionally independent NHPP processes, and the total measurement number follows a Poisson distribution with rate $\Lambda_{\text{n}}^{\text{s}}=\sum_{k=0}^{K_n}\Lambda_{n,k}$. \ql{The joint likelihood given in \cite{gilholm2005poisson} is 
\vspace{-0.5em}
\begin{align}\label{eq: marginal likelihood poisson}
        &p(Z_{n},M_n|{X}_{n}) 
        =\frac{e^{-\Lambda_{\text{n}}^{\text{s}}}}{M_n !} \prod_{j=1}^{M_n}\bigg(\sum_{k=0}^{K_n}\Lambda_{n,k}  \ell(Z_{n,j};X_{n,k})\bigg),
\end{align}
Here we adopt the conditional measurement likelihood
$p(Z_n|X_n,M_n)$ as $M_n$ is observed; each
measurement follows a finite mixture distribution with $K_n+1$ components corresponding to the $K_n$ objects and clutter:
\begin{equation}\label{eq:conditional likelihood}
p(Z_n| X_n,M_n)
=
\prod_{j=1}^{M_n}
\left[
\sum_{k=0}^{K_n}
\frac{\Lambda_{n,k}}{\Lambda_n^{\rm s}}
\ell(Z_{n,j};X_{n,k})
\right].
\end{equation}
where $\ell({Z}_{n,j};{X}_{n,k})$ is a density function of $Z_{n,j}$ parametrised by $X_{n,k}$. }
Each $Z_{n,j}$ may originate from any object or clutter
\vspace{-0.5em}
\begin{equation} 
 \hspace{-0.8em}  \ell({Z}_{n,j};\hspace{-0.1em}{X}_{n,k}\hspace{-0.2em})=\hspace{-0.2em}\begin{cases} \hspace{-0.2em}
    \mathcal{N}({Z}_{n,j};\hspace{-0.1em} H X_{n,k},R_{n,k}\hspace{-0.1em}), & \hspace{-0.5em}\text{$k\neq 0 $; (object)}\\ \hspace{-0.2em}
     \frac{1}{V}, & \hspace{-0.5em}\text{$k= 0 $; (clutter)}
\end{cases}
\label{measurement model}
\end{equation}
In \eqref{measurement model}, we assume the object originated measurement follows a linear Gaussian model while clutters are uniformly distributed in the observation area $V$. The observation matrix 
\ql{$H = I_D \otimes \begin{bmatrix}1 & 0\end{bmatrix}$},
so that only the position component in each coordinate is observed. 
$R_{n,k}$ denotes the sensor noise covariance for a point object and shape for an extended object.
{\color{red}
This conditional likelihood omits the additional cardinality information contained in $p(M_n|X_n)$. STARS can also accommodate the joint likelihood \eqref{eq: marginal likelihood poisson} by multiplying the RJ--MH acceptance ratio by the corresponding count likelihood ratio.}

\ql{As discussed in \cite{li2023adaptive}, reformulating the NHPP measurement model to explicitly reintroduce the association variables has been shown to improve computational efficiency.} Specifically, the measurement model in \eqref{eq:full target posterior filtering pdf} is $p(Z_{n}, \theta_{n} | X_{n},M_n ) = p(Z_{n}|{X}_{n},\theta_{n}, M_n) p(\theta_{n}|{K}_{n},M_n)$, 
and the $M_n$ measurements are conditionally independent: 
\vspace{-0.5em}
\begin{align} \label{pdf_z2}
  &   p(Z_{n}|{X}_{n},\theta_{n},M_n)= \prod_{j=1}^{M_n}\ell(Z_{n,j};X_{n,\theta_{n,j}}), \\[-2.2em]\notag
\end{align}
where $\ell(Z_{n,j};X_{n,\theta_{n,j}})$ is defined in \eqref{measurement model}.

The association prior $p(\theta_{n}|K_{n},M_n)$ factorises as the product of $M_n$ independent association priors, where each association prior $p(\theta_{n,j}|K_n)$ is a categorical distribution with support $\theta_{n,j} \in \{0,..,K_n\}$ (see \cite{li2023adaptive} for details):
\begin{align} \label{pdf_z3}
   \hspace{-0.6em}  p(\theta_{n}|K_{n},M_n)&=\prod_{j=1}^{M_n}\hspace{-0.1em} p(\theta_{n,j}|K_{n}\hspace{-0.1em})=\prod_{j=1}^{M_n}\prod_{k=0}^{K_n} \hspace{-0.1em}\left(\hspace{-0.1em}\frac{\Lambda_{n,k}}{\Lambda_{\text{n}}^{\text{s}}}\hspace{-0.1em}\right)^{\hspace{-0.2em}[\theta_{n,j}=k]}. \\[-2em]\notag
\end{align}
This parallelisability is exploited in the sampling steps to improve computational efficiency as described in
Section~\ref{sec: rjmcmc}.

In Sections~\ref{fast rb}-\ref{sec:partition-posterior}, we address the sequential inference task of estimating the time-varying object cardinality, kinematic states, and data associations. For clarity and to highlight the core algorithmic structure, we assume a fixed shape parameter $R_{n,k}$ throughout these sections.
Extensions to unknown $R_{n,k}$ and other latent quantities (e.g., measurement rates) are straightforward within the same sampling scheme. As an example, detailed implementations for sampling unknown $R_n$ are provided in Appendix~D, with corresponding joint shape-estimation results reported in Section~\ref{sec:shapeest}.

\vspace{-0.5em}
\section{A fast Rao-Blackwellised Scheme}\label{fast rb}
To preserve an efficient parallel structure while retaining the variance-reduction benefits of Rao-Blackwellisation (RB), we adopt a non-collapsed RB strategy targeting
the joint posterior $p(X_n, \theta_{1:n}, L_{1:n} | Z_{1:n})$. RB is enabled here because the kinematic state-space model is linear Gaussian conditional on the associations $\theta_{1:n}$ and labels $L_{1:n}$. Thus only $\theta_{1:n}$, $L_{1:n}$ require sampling, and $X_n$ can be marginalised analytically via Kalman filtering (KF).

In principle, a standard RB would analytically
marginalise $X_n$ and construct a sampler directly targeting the collapsed posterior $p(\theta_{1:n}, L_{1:n} | Z_{1:n})$. Such a fully collapsed strategy normally requires repeated evaluation of marginal likelihood terms per iteration, which could be computationally intensive (see, e.g., \cite{li2023adaptive}). More importantly, a standard RB cannot exploit the parallelisable structure of the association variables in \eqref{marginal assc likelihood poisson2}, where conditional on the kinematic states, each $\theta_{n,j}$, $ 
j=1,...,M_n$ can be sampled independently and in parallel. 
This parallelisability is crucial for scalable inference in dense, high-clutter scenarios. 

For this reason, we use a non-collapsed RB strategy that preserves this parallel structure. 
Specifically, at each time step \(n\), we first sample from the joint posterior $p(X_n, \theta_{1:n}, L_{1:n} | Z_{1:n})$. After convergence, the samples of \(X_n\) are discarded, and the retained samples of \({(\theta_{1:n},L_{1:n})}\) form an empirical approximation to the marginal posterior \(p(\theta_{1:n},L_{1:n}| Z_{1:n})\).
Subsequently, we can compute the posterior $p(X_n | Z_{1:n})$ of the linear Gaussian state $X_n$ directly from $p(X_n, \theta_{1:n}, L_{1:n} | Z_{1:n})$ by marginalising out $\theta_{1:n}$, $ L_{1:n}$. 

In detail, by the marginal-conditional decomposition, at each time step $n$ the posterior factorises as
\vspace{-0.5em}
\begin{align}\notag
&p(X_n, \theta_{1:n}, L_{1:n} | Z_{1:n})\\\label{eq:rb  marginal-conditional}
&= p(\theta_{1:n}, L_{1:n} | Z_{1:n}) \,
   p(X_n | \theta_{1:n}, L_{1:n}, Z_{1:n}).\\[-2em]\notag
\end{align}
Accordingly, we approximate $p(\theta_{1:n}, L_{1:n} | Z_{1:n})$ in \eqref{eq:rb  marginal-conditional} using $N_p$ unweighted samples 
$\{ \theta_{1:n}^{(p)}, L_{1:n}^{(p)} \}_{p=1}^{N_p}$. 
Thus, the marginal posterior of the state \(X_n\) is a Gaussian mixture:
\vspace{-0.5em}
\begin{equation}\label{eq:rbx}
p(X_n | Z_{1:n})
\approx \frac{1}{N_p} \sum_{p=1}^{N_p} 
p(X_n | \theta_{1:n}^{(p)}, L_{1:n}^{(p)}, Z_{1:n}), \\[-0.9em]
\end{equation}
where each component \(p(X_n |\theta_{1:n}^{(p)}, L_{1:n}^{(p)}, Z_{1:n})\) is Gaussian computed via KF prediction and update recursions as follows.

First, for the prediction step, under a Gaussian initial prior and the linear-Gaussian transition densities in~\eqref{eq:transition-full-index}, the predictive density has the closed form
\vspace{-0.5em}
\begin{equation}
\label{eq:transition_densities_prediction_ln}
p(X_n|L_{1:n}^{(p)},\theta_{1:n-1}^{(p)},Z_{1:n-1})\!
=\!\!\!\!
\prod_{\ell\in L_n^{(p)}}
\mathcal \!\!\!N\!(
X_{n,\ell};
\mu_{n|n-1,\ell}^{(p)},
\Sigma_{n|n-1,\ell}^{(p)}),
\end{equation}
For notational simplicity, we use unified predictive parameters
$(\mu_{n|n-1,\ell}^{(p)},\Sigma_{n|n-1,\ell}^{(p)})$ for each
$\ell\in L_n^{(p)}$, corresponding to either the birth prior or the KF prediction:
\vspace{-0.5em}
\begin{align}
\label{eq:predicted mean conv}
&(\mu_{n|n-1,\ell}^{(p)},\Sigma_{n|n-1,\ell}^{(p)})
\\\notag
&=
\begin{cases}
(\mu_b,C_b),
& \ell\in L_n^{b,(p)},\\[1mm]
\left(
F\mu_{n-1|n-1,\ell}^{(p)},
F\Sigma_{n-1|n-1,\ell}^{(p)}F^\top+P
\right),
& \ell\in L_n^{s,(p)}.
\end{cases}
\end{align}

For the KF update step, each $p(X_n | \theta_{1:n}^{(p)}, L_{1:n}^{(p)}, Z_{1:n})$ is
% \vspace{-0.5em}
\begin{equation}
\label{eq:rb_xn_update2_ln}
p(X_n|\theta_{1:n}^{(p)},L_{1:n}^{(p)},Z_{1:n})
=\!\!\!
\prod_{\ell\in L_n^{(p)}}
\mathcal \! \! N\!(
X_{n,\ell};
\mu_{n|n,\ell}^{(p)},
\Sigma_{n|n,\ell}^{(p)}
),
\end{equation}
where $\mu_{n|n,\ell}^{(p)}$ and $\Sigma_{n|n,\ell}^{(p)}$ are updated by KF. Detailed derivations of
\eqref{eq:transition_densities_prediction_ln}--\eqref{eq:rb_xn_update2_ln} and the corresponding KF recursions are given in Appendix~B.

\begin{algorithm}[t]
\caption{STARS at time step $n$}
\label{alg:STARS_iteration}
\small
\hspace{-1em}\textbf{For} iteration $m=1,\dots,M_{\text{Gibbs}}$ \textbf{do}:\\
\textbf{Step 1: Backward Gibbs Sampling}\\
Sample $(\theta_{1:n-1}^{m},L_{1:n-1}^{m})$ from  conditional \eqref{eq:backward-conditional}.
\\
\textbf{Step 2: Inner RJMCMC Chain }\\
Sample $(\theta_{n}^{m}, L_n^{m}, X_n^{m})$ from  conditional \eqref{eq:forward-conditional} as follows:
\begin{enumerate}
\item \ql{Initialisation $(X_n^{[0]}, L_n^{[0]}, \theta_n^{[0]})$ using \eqref{eq:persistent-rj-init}}.
\item For iteration $r=0,\dots,M_{\text{RJ}}-1$:\\
(a) Select move type: birth with probability $p_b$, death with probability $p_d$;
then propose $(L_n',X_n')$.\\
(b) Accept $(L_n^{[r+1]},X_n^{[r+1]}) = (L_n',X_n')$ with probability $\alpha = \min\{1,\rho\}$ defined in
\eqref{eq:rho-general}. If accepted, sample associations $\theta_{n,j}^{[r+1]}
$, $j=1,...,M_n$ in parallel from $p(\theta_{n,j} | Z_{n,j},X_n^{[r+1]})$.\\
(c) (optional) Local Gibbs update of $X_n$ and $\theta_n$.
\item Return $(L_n^{m},X_n^{m}, \theta_n^m)$. 
\end{enumerate}
%\medskip
\textbf{Step 3: Gibbs Refinement Step for $(\theta_{n}^{m}, X_n^{m})$}\\
For $s=1,\ldots,M_{\mathrm{ref}}$:
\begin{enumerate}
\item Sample object states $X_n^{m}$ from their conditional \eqref{eq:gibbs ref x}.
\item Sample associations $\theta_n^{m}$ independently from \eqref{marginal assc likelihood poisson2}.
\end{enumerate}
\ql{After burn-in, output particles ${\{(\theta_{1:n}^{(p)},L_{1:n}^{(p)},X_n^{(p)})\}_{p=1}^{N_p}} \sim p(X_n,\theta_{1:n},L_{1:n}| Z_{1:n})$; retaining only ${(\theta_n^{(p)},L_n^{(p)},X_n^{(p)})}$ gives the empirical approximation to the filtering posterior
$p(X_n,\theta_n,L_n| Z_{1:n})$}
\end{algorithm}

\section{Design of the STARS tracker}\label{sec: rjmcmc}
Building on the fast RB scheme in Section~\ref{fast rb}, we propose STARS to infer the joint posterior at time step $n$:
\vspace{-0.5em}
\begin{align}\label{eq:joint-posterior-ln}
&p(X_n, \theta_{1:n}, L_{1:n} | Z_{1:n}) \\\notag
&= \frac{p(Z_n | \theta_n, X_n, M_n)}{p(Z_n | Z_{1:n-1}, M_n)} 
p(\theta_n | L_n, M_n) 
p(L_n | L_{n-1}) \\ \notag
&\quad \times
p(X_n | \theta_{1:n-1}, L_{1:n}, Z_{1:n-1}) 
p(\theta_{1:n-1},L_{1:n-1} | Z_{1:n-1}), \\[-2em]\notag
\end{align}
which follows directly from the recursive Bayesian update. Here, \(p(L_n | L_{n-1})\) is the label transition model in~\eqref{eq:label transition}; \(p(X_n | \theta_{1:n-1}, L_{1:n}, Z_{1:n-1})\) 
is the predictive density in~\eqref{eq:transition_densities_prediction_ln}; $p(Z_{n}|\theta_{n}, X_{n}, M_n)$ is the measurement likelihood in \eqref{pdf_z2}, and $ p(\theta_n|L_{n}, M_n)$ is the association prior in \eqref{pdf_z3}.

\paragraph*{\ql{Overview of STARS}}
The design of STARS combines sequential blocked Gibbs updates with an inner RJMCMC chain and partially overlapping refinement blocks. Such partially overlapping blocks have been shown to improve mixing relative to strictly disjoint Gibbs samplers \cite{singh2017blocking}. The structure of STARS is given in Algorithm~\ref{alg:STARS_iteration}. At each outer iteration $m$, STARS updates $(\theta_{1:n}^{m}, L_{1:n}^{m}, X_n^{m})$ through three steps. 
\ql{Step~1 resamples the previous discrete history conditional on the current-time variables. Step~2 applies $M_{\mathrm{RJ}}$ reversible-jump transitions to the current-time block $(\theta_n,L_n,X_n)$, conditional on the newly sampled history. Step~3 then locally refines the current-time object states and association variables. Both Steps~1 and~3 admit closed-form updates. }

\ql{Specifically, for Step~2, the inner RJMCMC chain starts from the current-time state retained from outer iteration $m-1$, rather than being independently reinitialised at each outer iteration. Each reversible-jump Metropolis-Hastings (RJ-MH) transition leaves the Step~2 conditional distribution invariant; hence any finite number $M_{\mathrm{RJ}}\geq1$ of such transitions defines a valid Metropolis-within-Gibbs update while $M_{\mathrm{RJ}}$ controls only trans-dimensional mixing efficiency. 
Thus, unlike the conventional single-transition implementation of Metropolis-within-Gibbs, Step~2 performs multiple RJMCMC transitions, forming a short trans-dimensional inner chain that can traverse multiple birth and death moves within one outer iteration. Two further designs improve the sampling efficiency. First, Gaussian-mixture birth proposals guide new-object proposals towards plausible regions while retaining multiple competing birth hypotheses. Second, by exploiting the partially analytical structure of the acceptance ratio, rejected moves can be identified before association sampling, so that the more expensive association update is performed only for accepted moves. This early termination is exact and does not alter the acceptance probability or the invariant target distribution.}

\ql{The following subsections provide the detailed implementation of the three steps in Algorithm~\ref{alg:STARS_iteration}.}
From the previous time step $n-1$, we retain particles
$\{(\theta_{1:n-1}^{(p)},L_{1:n-1}^{(p)})\}_{p=1}^{N_p}$ approximating
$p(\theta_{1:n-1},L_{1:n-1}| Z_{1:n-1})$.
Assume that at outer iteration $m-1$, we have samples $(\theta_{1:n}^{m-1},L_{1:n}^{m-1},X_n^{m-1})$. 

\vspace{-0.5em}
\subsection{Step 1: Backward Gibbs Sampling}
The Step 1 conditional distribution follows from 
\eqref{eq:joint-posterior-ln}:
\vspace{-0.5em}
\begin{align}\label{eq:backward-conditional}
&p(\theta_{1:n-1}, L_{1:n-1} | \theta_{n}^{m-1}, L_n^{m-1}, X_n^{m-1}, Z_{1:n})\\[-0.3em]\notag
&\propto\sum_{p=1}^{N_p}p(X_n^{m-1} | \theta_{1:n-1}^{(p)},L_{1:n-1}^{(p)},L_n^{m-1},Z_{1:n-1})
p(L_n^{m-1} | L_{n-1}^{(p)}) 
\\&\qquad\qquad\times \delta_{(\theta_{1:n-1}^{(p)},L_{1:n-1}^{(p)})}(\theta_{1:n-1},L_{1:n-1}),\notag
\\[-2.2em]\notag
\end{align}
where the first and second terms are computed by \eqref{eq:transition_densities_prediction_ln} and 
\eqref{eq:label transition}, respectively. Thus, sampling \((\theta_{1:n-1}^{m},L_{1:n-1}^{m})\) can be implemented by drawing an index \(r\in\{1,\dots,N_p\}\)
with weights proportional to the summands in~\eqref{eq:backward-conditional}, and then setting \((\theta_{1:n-1}^{m},L_{1:n-1}^{m})=(\theta_{1:n-1}^{(r)},L_{1:n-1}^{(r)})\).
The corresponding predicted means and covariances from Gaussian component \(r\) are used in Steps 2--3. 

\vspace{-0.5em}
\subsection{Step 2: Inner RJMCMC Update}\label{sec:rjmcmc chain}
The Step 2 conditional target distribution is 
\begin{align}\label{eq:forward-conditional}
&p(\theta_n, L_n, X_n | \theta_{1:n-1}^{m}, L_{1:n-1}^{m}, Z_{1:n}) \\
&\quad\propto\;
p(Z_n | X_n, \theta_n, M_n)\,
p(\theta_n | L_n, M_n)\,
p(L_n | L_{n-1}^{m})\,\notag\\\notag
&\quad \quad \times
p(X_n | \theta_{1:n-1}^{m}, L_{1:n-1}^{m}, L_n, Z_{1:n-1}),\\[-2.0em]\notag
\end{align}
which is derived from \eqref{eq:joint-posterior-ln} conditioned on the Step~1 history sample $(\theta_{1:n-1}^{m},L_{1:n-1}^{m})$. Since direct sampling from \eqref{eq:forward-conditional} is unavailable, Step~2 is implemented as a multiple-step reversible-jump Metropolis-within-Gibbs kernel with invariant distribution $p(\theta_n, L_n, X_n | \theta_{1:n-1}^{m}, L_{1:n-1}^{m}, Z_{1:n})$. 

\subsubsection{Outline of RJMCMC}\label{sec:rjmcmc_outline}
Throughout Step~2, the history $(\theta_{1:n-1}^{m},L_{1:n-1}^{m})$ from Step 1 is held fixed.
Denote the evolving RJ state by
$U_n^{[r]}=(\theta_n^{[r]},L_n^{[r]},X_n^{[r]})$, $r=0,\ldots,M_{\mathrm{RJ}}$.

\paragraph{Initialisation}
\ql{Step~2 starts from the current-time state retained by the outer chain:}
\vspace{-.5em}
\begin{equation}\label{eq:persistent-rj-init}
\ql{U_n^{[0]}
=(\theta_n^{[0]},L_n^{[0]},X_n^{[0]})
=(\theta_n^{m-1},L_n^{m-1},X_n^{m-1}).}
\end{equation}

Next, for $r=0,\ldots,M_{\mathrm{RJ}}-1$, we  apply the reversible-jump Metropolis-Hastings (RJ-MH) transition as follows.
\paragraph{RJ-MH draw} 
Given the current state $U_n^{[r]}$, we propose a new state $U_n'=(\theta_n',L_n',X_n')$ from a factorised proposal
\vspace{-0.5em}
\begin{align}\label{eq:general proposal}
q(U_n'|U_n^{[r]},Z_{1:n})
&=q(\theta_n'|X_n',Z_n)\,q(X_n',L_n'|X_n^{[r]},L_n^{[r]},Z_{1:n}),\\[-2.0em]\notag
\end{align}
and accept with an acceptance probability
\vspace{-0.5em}
\begin{align}\label{eq:alpha-general}
\alpha &= 
\min\!\left( 1,\, \rho \right),\\[-2.2em]\notag
\end{align}
where the generic RJ-MH ratio $\rho$ is
\begin{align}\label{eq:general rjmh rho}
   \rho = \frac{p(U_n'| \theta_{1:n-1}^{m}, L_{1:n-1}^{m}, Z_{1:n})q(U_n^{[r]}| U_n' , Z_{1:n})}{p(U_n^{[r]}| \theta_{1:n-1}^{m}, L_{1:n-1}^{m}, Z_{1:n})q(U_n'| U_n^{[r]}, Z_{1:n})} .
\end{align}
For the moves in this work, the Jacobian factor of RJMCMC equals~1.
If accepted, we set $U_n^{[r+1]}=U_n'$; otherwise, retain $U_n^{[r+1]}=U_n^{[r]}$.
\ql{
After $M_{\mathrm{RJ}}$ transitions, we set
$(\theta_n^m,L_n^m,X_n^m)=U_n^{[M_{\mathrm{RJ}}]}$.
Since Step~2 starts from the current-time state retained by the
outer chain in~\eqref{eq:persistent-rj-init}, it constitutes a
reversible-jump Metropolis-within-Gibbs update. Each
transition preserves the conditional distribution
in~\eqref{eq:forward-conditional}~\cite{green1995reversible}.
Any fixed finite composition of these transitions, together
with the Gibbs updates in Steps~1 and~3, therefore preserves
the joint target induced by the retained-particle approximation
at time $n-1$~\cite{chib1995understanding}.
Consequently, the inner chain need not converge separately
within each outer Gibbs iteration, and the choice of
$M_{\mathrm{RJ}}\geq1$ affects only the mixing efficiency.
}

\subsubsection{Parallelisable Association Proposal with Early Termination of Rejected RJMCMC Moves and Simplified Acceptance Ratio $\rho$}
We now propose an efficient and parallelisable proposal for the association variables that avoids wasted sampling caused by rejected RJMCMC moves. Specifically, we set the association proposal to its full conditional 
\vspace{-0.5em}
\begin{equation}\label{eq: q theta}
\hspace{-0.5em}
q(\theta_n | X_n, Z_{n}) = 
p(\theta_n | X_n, Z_{n})= \hspace{-0.2em}\prod_{j=1}^{M_n} \hspace{-0.2em} p(\theta_{n,j}| Z_{n,j},X_n),
\end{equation}
which follows from the conditional independence of the NHPP model (Section \ref{sec:measurement model}), and each $p(\theta_{n,j}| Z_{n,j},X_n)$ has a closed-form
categorical distribution:
\vspace{-0.5em}
\begin{align}\label{marginal assc likelihood poisson2}
  p(\theta_{n,j}|Z_{n,j},X_{n}) 
   &\propto \prod_{k=0}^{K_n} \Big(\Lambda_{n,k} \ell({Z}_{n,j};{X}_{n,k})\Big)^{[\theta_{n,j}=k]} .
\\[-2em]\notag
\end{align}
Thus, association $\theta_{n,j}$, $j=1,\ldots,M_n$, are sampled in parallel.

Most importantly, the association proposal in~\eqref{eq: q theta} yields the partial analytic structure of~\cite{godsill2001relationship}: $\theta_n'$ need not be sampled unless the proposed RJ-MH move in $(X_n',L_n')$ is accepted, while preserving the valid joint transition for $(\theta_n,L_n,X_n)$.

To see it clearly, under the proposals~\eqref{eq:general proposal}, \eqref{eq: q theta}, and the target~\eqref{eq:forward-conditional}, the generic RJ-MH ratio~\eqref{eq:general rjmh rho}
simplifies to
\vspace{-0.5em}
\begin{align}\notag
\rho &= 
\frac{p(Z_n| X_n',M_n)}{p(Z_n| X_n^{[r]},M_n)}\frac{
p(X_n'| \theta_{1:n-1}^{m},L_{1:n-1}^{m},L_n',Z_{1:n-1})
}{
p(X_n^{[r]}| \theta_{1:n-1}^{m},L_{1:n-1}^{m},L_n^{[r]},Z_{1:n-1})
}\\\label{eq:rho-general}
&\times \frac{p(L_n'| L_{n-1}^{m})}{p(L_n^{[r]}| L_{n-1}^{m})}
\frac{
q(X_n^{[r]},L_n^{[r]}| X_n',L_n',Z_{n})
}{
q(X_n',L_n'| X_n^{[r]},L_n^{[r]},Z_{n})
},\\[-2em]\notag
\end{align}
which is derived by using the identity property:
\vspace{-0.5em}
\begin{align}\label{eq:theta-cancel}
\hspace{-0.5em}\frac{
p(Z_n|\theta_n, X_n, M_n)\,
p(\theta_n| L_n, M_n)
}{
q(\theta_n | X_n, Z_n)
}
= p(Z_n| X_n, M_n).\\[-2em]\notag
\end{align}
Thus, the $\theta_n$-dependent terms cancel in the RJ-MH ratio, leaving only the association marginal likelihood $p(Z_n| X_n,M_n)$, which can be evaluated by \eqref{eq:conditional likelihood}.

In Sections~\ref{sec:candidate-births} and~\ref{sec:Birth death Moves and Acceptance Ratios}, we develop a mixture of proposal mechanisms for
$q(X_n,L_n | X_n^{[r]},L_n^{[r]},Z_{1:n})$ 
in \eqref{eq:rho-general} to improve sampling efficiency. The construction of the birth/death proposals and the resulting proposal ratios are given below. Throughout, we retain the association proposal~\eqref{eq: q theta}, so that the RJ-MH ratio simplifies to~\eqref{eq:rho-general}.

\subsubsection{Candidate Birth Component Construction}\label{sec:candidate-births}
Before defining $q(X_n,L_n | X_n^{[r]},L_n^{[r]},Z_{1:n})$ in Section~\ref{sec:Birth death Moves and Acceptance Ratios}, we first describe the candidate birth components used to construct the birth/death proposals.

\paragraph{Clustering}
At time step $n$, we cluster the current measurements $Z_n$
(e.g., using DBSCAN) to identify plausible birth locations.
We retain $N_b\leq M_{n}$ clusters, with empirical positional
means and covariances $\{(m_c,\Sigma_c)\}_{c=1}^{N_b}$.
Each retained cluster is assigned a provisional label  $(n,c)$, $c \in \{1,...,N_b\}$.
For each cluster $c$, we construct a full-state Gaussian birth proposal $\mathcal N(X;\mu_c^{\mathrm B},\Sigma_c^{\mathrm B})$, where the positional
mean and covariance are given by $(m_c,\Sigma_c)$ and the velocity components are inherited from the Gaussian birth prior in \eqref{eq:birth-index}.

\paragraph{Alignment}
To avoid double-labelling, we compare each candidate location $m_c$ with the predicted states of all potential surviving objects.
Let $\mathcal{L}_{n-1}^{E} = \bigcup_{p=1}^{N_p} L_{n-1}^{(p)}$ denote the set of labels appearing in the posterior samples at time \(n-1\). 
For each label \(\ell\in\mathcal L_{n-1}^{E}\), we collect the subset of particles in which this label is present, $\mathcal P_{\ell}
=
\{\,p\in\{1,\dots,N_p\}:\ell\in L_{n-1}^{(p)}\,\}$,
and summarise the corresponding predicted state by the empirical first- and second-order moments
\vspace{-0.5em}
\begin{align}\label{eq:average predicted mean}
&\tilde{\mu}_{n| n-1,\ell}
\;=\;
\frac{1}{\lvert \mathcal{P}_\ell \rvert}
\sum_{p \in \mathcal{P}_\ell}
\mu_{n| n-1,\ell}^{(p)}, \\[-0.3em]
&\tilde \Sigma_{n| n-1,\ell} 
\;=\; 
\frac{1}{\lvert \mathcal{P}_\ell \rvert} 
\sum_{p \in \mathcal{P}_\ell} 
\Sigma_{n| n-1,\ell}^{(p)}
\\[-0.3em]\notag
&+
\frac{1}{\lvert \mathcal{P}_\ell \rvert} 
\sum_{p \in \mathcal{P}_\ell} 
\bigl(\mu_{n| n-1,\ell}^{(p)} - \tilde{\mu}_{n| n-1,\ell}\bigr)
\bigl(\mu_{n| n-1,\ell}^{(p)} - \tilde{\mu}_{n| n-1,\ell}\bigr)^\top ,
\\[-2.0em]\notag
\end{align}
where \(\mu_{n| n-1,\ell}^{(p)}\) and \(\Sigma_{n| n-1,\ell}^{(p)}\) are the predicted mean and covariance obtained from \eqref{eq:predicted mean conv}.

For each candidate cluster \(c=1,\dots,N_b\), if $\mathcal L_{n-1}^{E}\neq\varnothing$,  we compute a proximity score \(d_{c,\ell}\) between its location \(m_c\) and the predicted position \(H\tilde{\mu}_{n| n-1,\ell}\) of each existing label \(\ell\in\mathcal{L}_{n-1}^{E}\).
Specifically, we use the Mahalanobis distance
$d_{c,\ell}
=
(m_c-H\tilde{\mu}_{n| n-1,\ell})^\top
\bigl(H\tilde{\Sigma}_{n| n-1,\ell}H^\top\bigr)^{-1}
(m_c-H\tilde{\mu}_{n| n-1,\ell})$, and apply a \(\chi^2\) gate with threshold $\tau_b=\chi^2_D(1-\alpha_b)$
for a user-specified gating level \(\alpha_b\in(0,1)\) (e.g.\ \(\alpha_b=0.01\)).
Let $\ell_c^\star := \arg\min_{\ell\in\mathcal{L}_{n-1}^{E}} d_{c,\ell}$. 
If \(d_{c,\ell_c^\star}<\tau_b\), the candidate is deemed to correspond to an existing object, and its provisional label \((n,c)\) is replaced by the matched label \(\ell_c^\star\); otherwise, it retains the new-birth label \((n,c)\). 

The resulting set of birth candidate components is
\vspace{-0.5em}
\begin{align}\label{eq:cand_birth_components}
\mathcal{B}_n
&:=
\bigl\{\, (w_c, \mu_c^{\mathrm B}, \Sigma_c^{\mathrm B}, \ell_c) : c=1,\dots,N_b \,\bigr\}, \notag\\
\ell_c
&:=
\begin{cases}
\ell_c^\star, & d_{c,\ell_c^\star}<\tau_b,\\
(n,c), & \text{otherwise},
\end{cases}
\\[-2.2em]\notag
\end{align}
where $w_c$ is the weight of the Gaussian mixture component. The candidate label set is $\mathcal{L}_n^{\mathcal B}:=\{\ell_c:\,c=1,\dots,N_b\}$. \ql{Birth states are sampled from Gaussian proposal components,
rather than being restricted to the discrete cluster locations.} If multiple clusters are matched to the same existing label, only the closest one retains that label while the others retain their provisional new-birth labels \((n,c)\).
The weights \(w_c\) may be set uniformly, \(w_c=1/N_b\), or proportionally to the cluster sizes, $w_c=n_c/\sum_{c=1}^{N_b}n_c$,
where \(n_c\) is the number of measurements assigned to cluster \(c\). {\color{red}Note that there is a data-dependent upper bound on the number of births per frame. This may restrict the representation of
closely spaced births, but can be alleviated, e.g., by adjusting the DBSCAN clustering parameters.}

\subsubsection{Birth/death Moves}\label{sec:Birth death Moves and Acceptance Ratios}
At the \(r\)-th RJMCMC iteration, the sampler selects a birth move or a death move with probabilities \(p_b\) and \(p_d\), respectively, where \(p_b+p_d=1\).
To preserve reversibility and improve acceptance rates, we restrict the sampler to single-object moves, so that at most one object is added or removed in each RJMCMC iteration. The proposal ratios below are written for the common case in which both birth and death moves are available.

\paragraph{Birth move}
In a birth move, we propose one additional label and its corresponding state from a Gaussian-mixture candidate pool, while leaving all existing object states unchanged. Unlike a standard birth kernel that proposes only newly born objects, we additionally allow reactivation of objects with labels that were present at time \(n-1\) in the Step-1 history sample \(L_{n-1}^{m}\) at outer iteration \(m\).

Let \(\mathcal{L}_n^{\mathcal B}\) denote the set of birth-candidate labels at time \(n\), constructed in Section~\ref{sec:candidate-births}. Given the current label set \(L_n^{[r]}\), the set of admissible birth labels is
\vspace{-0.5em}
\begin{equation}\label{eq:avail_birth_labels}
\mathcal{L}_{n}^{\mathcal B,[r]}
:=
(\mathcal{L}_n^{\mathcal B}\cup L_{n-1}^{m})\setminus L_n^{[r]},\\[-0.5em]
\end{equation}
which contains all admissible birth labels: newly born labels at time step \(n\) and labels of previously existing objects reinstated from \(L_{n-1}^{m}\), with any labels already present in \(L_n^{[r]}\) removed.

For each \ql{$\ell\in\mathcal L_n^{\mathcal B,[r]}$, let
$(\widetilde w_\ell^{[r]},\mu_\ell,\Sigma_\ell)$ }denote its normalised mixture weight and Gaussian component parameters $(\mu_\ell,\Sigma_\ell)$:
\begin{equation}
(\mu_\ell,\Sigma_\ell)
=
\begin{cases}
(\mu_{n|n-1,\ell}^{m},\Sigma_{n|n-1,\ell}^{m}),
& \ell\in L_{n-1}^{m},\\[1mm]
(\mu_c^{\mathrm B},\Sigma_c^{\mathrm B}),
&\!\!\!\!\!\!\!\!\! \ell=\ell_c\in
\mathcal L_n^{\mathcal B}\setminus L_{n-1}^{m}.
\end{cases}
\label{eq:birth_pool_params}
\end{equation}
where \(\mu_{n| n-1,\ell}^{m}\) and \(\Sigma_{n| n-1,\ell}^{m}\) are the predicted mean and covariance of the object with label \(\ell\) in the label set \(L_{n-1}^{m}\) sampled at iteration \(m\). 
For labels reinstated from $L_{n-1}^{m}$, positive mixture weights may be
chosen uniformly or proportionally to their particle support. For new labels, the corresponding cluster weights $w_c$ are used. The resulting weights \ql{$\widetilde w_\ell^{[r]}$ are normalised over the
currently admissible set, so that $\widetilde w_\ell^{[r]}>0$, $\sum_{\ell\in\mathcal L_n^{\mathcal B,[r]}}\widetilde w_\ell^{[r]}=1$. }
Note that \(\mathcal{L}_{n}^{\mathcal{B},[r]}\) includes not only new birth labels, but also labels in \(L_{n-1}^{m}\setminus L_n^{[r]}\).  If \(\mathcal{L}_{n}^{\mathcal B,[r]}=\varnothing\), the birth move is disabled at the \(r\)-th RJMCMC iteration.

Then, the label proposal for the birth move is
\vspace{-0.5em}
\begin{equation}\label{eq:birth_label_proposal}
q_{\text{b}}(L_n | L_n^{[r]}, Z_n)
=\sum\nolimits_{\ell\in \mathcal{L}_{n}^{\mathcal{B},[r]}}
\widetilde w_\ell^{[r]}\,
\delta_{L_n^{[r]}\cup\{\ell\}}(L_n).
\end{equation}
That is, a label $\ell'$ is sampled from
$\mathcal{L}_{n}^{\mathcal B,[r]}$ according to the categorical distribution with weights $\{\widetilde w_\ell^{[r]}\}$, and the proposed label set is updated to $L_n' = L_n^{[r]}\cup\{\ell'\}$. Conditioned on the selected label $\ell'$ and the proposed label set
$L_n'$, the state vector is augmented by one additional element. We keep the existing object states fixed and draw the new state from the Gaussian component associated with $\ell'$:
\vspace{-0.3em}
\begin{align}\notag
&q_{\mathrm b}(X_n|X_n^{[r]},L_n^{[r]},L_n',Z_n) =
\ql{\delta_{X_n^{[r]}}\!(X_{n,-\ell'})
\mathcal N\!(X_{n,\ell'};
\mu_{\ell'},\Sigma_{\ell'})}.
\end{align}
\ql{where $X_{n,-\ell'}$ denotes the state vector obtained by removing the component with label $\ell'$ from $X_n$}. 

Thus, the joint birth proposal is
\vspace{-0.3em}
\begin{align}\notag
&q_{\text{b}}(X_n,L_n |
X_n^{[r]},L_n^{[r]},Z_n)
\\\notag
&=
\ql{\sum\nolimits_{\ell\in \mathcal{L}_{n}^{\mathcal{B},[r]}}
\widetilde w_\ell^{[r]}\,
\delta_{L_n^{[r]}\cup\{\ell\}}(L_n)\,
\delta_{X_n^{[r]}}\!(X_{n,-\ell})
\mathcal N\!(
X_{n,\ell};
\mu_\ell,
\Sigma_\ell)}.
\end{align}
Therefore, depending on the selected label, a birth move may either introduce a newly born object or reinstate a previously existing object.

\paragraph{Death move}
The death move is the reverse of the birth move: it removes one existing label and its associated state. Given $L_n^{[r]}\neq\varnothing$, we select a label $\ell'\in L_n^{[r]}$ for removal and set $L_n'=L_n^{[r]}\setminus\{\ell'\}$. The proposed state vector $X_n'$ is obtained by deleting from $X_n^{[r]}$ the component associated with
$\ell'$, denoted by $X_{n,-\ell'}^{[r]}$, while preserving the order of all remaining components. A simple choice is uniform deletion, $q_{\mathrm d}(\ell'|L_n^{[r]})=1/|L_n^{[r]}|$, and the joint death proposal is
% \vspace{-1.2em}
\begin{align}
&q_{\mathrm d}(X_n,L_n|X_n^{[r]},L_n^{[r]},Z_n)
\notag\\
&=
\sum_{\ell\in L_n^{[r]}}
\frac{1}{|L_n^{[r]}|}
\delta_{L_n^{[r]}\setminus\{\ell\}}(L_n)\,
\delta_{X_{n,-\ell}^{[r]}}(X_n).
\end{align}
The death move is disabled when $L_n^{[r]}=\varnothing$.
In practice, $p_b$ and $p_d$ can be tuned to balance acceptance rates.

\subsubsection{Acceptance probability}
Define the survival and birth label sets of the proposed sample $L_n'$ and current sample $L_n^{[r]}$, relative to $L_{n-1}^{m}$, by 
\begin{align}\label{eq:set label pre}
\mathbb{S}' &= L_n' \cap L_{n-1}^{m}, \qquad
\mathbb{B}' = L_n' \setminus L_{n-1}^{m}, \\\notag
\mathbb{S}^{[r]} &= L_n^{[r]} \cap L_{n-1}^{m}, \,\,\,\quad
\mathbb{B}^{[r]} = L_n^{[r]} \setminus L_{n-1}^{m},\\[-2.0em]\notag
\end{align}
where the time index \(n\) is omitted from \(\mathbb{S}\) and \(\mathbb{B}\) for notational simplicity.

First, from the label transition model in \eqref{eq:label transition} and the Rao-Blackwellised state predictive density in \eqref{eq:transition_densities_prediction_ln}, the label-prior ratio and state predictive density ratio in \eqref{eq:rho-general} simplify to
\vspace{-0.5em}
\begin{align}\label{eq:label-prior-ratio-lnb}
&\frac{p(L_n' | L_{n-1}^{m})}{p(L_n^{[r]} | L_{n-1}^{m})}
=\lambda_b^{|\mathbb{B}'|-|\mathbb{B}^{[r]}|}
\frac{|\mathbb{B}^{[r]}|!}{|\mathbb{B}'|!}
\left[\frac{p_s}{1-p_s}\right]^{|\mathbb{S}'|-|\mathbb{S}^{[r]}|},\\[0.8em]\label{eq:state-ratio-lnb}
&\frac{p(X_n' | \theta_{1:n-1}^{m}, L_{1:n-1}^{m}, L_n', Z_{1:n-1})}
     {p(X_n^{[r]} | \theta_{1:n-1}^{m}, L_{1:n-1}^{m}, L_n^{[r]}, Z_{1:n-1})} \\\notag
&=
\frac{
\displaystyle
\prod_{\ell \in \mathbb{S}^{\prime} \setminus \mathbb{S}^{[r]}}
\mathcal{N}\!\left(X_{n,\ell}' ; \mu^{m}_{n|n-1,\ell}, \Sigma^{m}_{n|n-1,\ell}\right)
\prod_{\ell \in \mathbb{B}^{\prime} \setminus \mathbb{B}^{[r]}}
p_0(X_{n,\ell}')
}{
\displaystyle
\prod_{\ell \in \mathbb{S}^{[r]} \setminus \mathbb{S}^{\prime}}
\mathcal{N}\!\left(X_{n,\ell}^{[r]} ; \mu^{m}_{n|n-1,\ell}, \Sigma^{m}_{n|n-1,\ell}\right)
\prod_{\ell \in \mathbb{B}^{[r]} \setminus \mathbb{B}^{\prime}}
p_0(X_{n,\ell}^{[r]})
},
\end{align}
where many common factors cancel, and the remaining terms are determined by the difference between the proposed and current label sets relative to $L_{n-1}^{m}$.
For notational convenience, \(X_{n,\ell}\) denotes the state component of \(X_n\) associated with label \(\ell\); analogously for \(X_{n,\ell}^{[r]}\) and \(X_{n,\ell}'\).

Next, the proposal ratio in \eqref{eq:rho-general} depends on the move type, as follows. The proposal ratios below are written for the case where both moves are available; at a boundary state, the corresponding actual move-selection probabilities are used.

\paragraph{Birth move}
A birth move selects a label $\ell'$ from
$\mathcal{L}_{n}^{\mathcal B,[r]}$ to form
$L_n'=L_n^{[r]}\cup\{\ell'\}$ and proposes the associated state $X_{n,\ell'}'\sim \mathcal{N}(\mu_{\ell'},\Sigma_{\ell'})$ with mixture weight $\widetilde w_{\ell'}^{[r]}$. The reverse death move deletes a uniformly selected label from $L_n'$. Thus,
\begin{align}\label{eq:proposal_ratio_birth}
&\frac{q(X_n^{[r]},L_n^{[r]}|X_n',L_n',Z_n)}
     {q(X_n',L_n'|X_n^{[r]},L_n^{[r]},Z_n)}=
\frac{p_d}{p_b}\,
\frac{q_{\mathrm d}(X_n^{[r]},L_n^{[r]}|X_n',L_n',Z_n)}
     {q_{\mathrm b}(X_n',L_n'|X_n^{[r]},L_n^{[r]},Z_n)}
\notag\\
&\qquad\qquad\qquad\qquad=\frac{p_d}{p_b}\,
\frac{1}{|L_n'|\,\widetilde w_{\ell'}^{[r]}\,
\mathcal{N}\!(X_{n,\ell'}';\mu_{\ell'},\Sigma_{\ell'})}.
\end{align}

\paragraph{Death move}
A death move removes a label $\ell^*\in L_n^{[r]}$ and its associated state $X_{n,\ell^*}^{[r]}$. The reverse birth move regenerates the same label and state from the corresponding Gaussian component. Let $\widetilde w_{\ell^*}'$ denote its mixture weight normalised over the admissible birth-label set in the reverse state $L_n'$. The proposal ratio is then
\begin{align}\notag
&\frac{q(X_n^{[r]},L_n^{[r]}|X_n',L_n',Z_n)}
     {q(X_n',L_n'|X_n^{[r]},L_n^{[r]},Z_n)}=
\frac{p_b}{p_d}\,
\frac{q_{\mathrm b}(X_n^{[r]},L_n^{[r]}|X_n',L_n',Z_n)}
     {q_{\mathrm d}(X_n',L_n'|X_n^{[r]},L_n^{[r]},Z_n)}
\\\label{eq:proposal_ratio_death}
&\qquad\qquad\qquad\quad=\frac{p_b}{p_d}\,|L_n^{[r]}|\,\widetilde w_{\ell^*}'\,
\mathcal{N}\!(X_{n,\ell^*}^{[r]};\mu_{\ell^*},\Sigma_{\ell^*}).
\end{align}
Substituting the label-prior ratio~\eqref{eq:label-prior-ratio-lnb}, the state predictive density ratio~\eqref{eq:state-ratio-lnb}, and the proposal ratio
(\eqref{eq:proposal_ratio_birth} for a birth move or
\eqref{eq:proposal_ratio_death} for a death move)
into the generic RJ--MH ratio~\eqref{eq:rho-general}
yields the acceptance probability
$\alpha=\min\{1,\rho\}$ for the proposed update $(X_n',L_n')$.

\vspace{-0.5em}
\subsection{Step 3: Gibbs Refinement Step}\label{sec: Gibbs refinement step}
To improve local mixing after the trans-dimensional update, we apply $M_{\mathrm{ref}}$ Gibbs-refinement sweeps that alternate between the object states $X_n$ and association variables $\theta_n$, conditional on the Step~1 history and the current label set $L_n^m$. Initialised by the Step~2 output $(X_n^m,\theta_n^m)$, each refinement sweep performs the following two updates:
\begin{enumerate}
    \item {Sample the object states:}\\  $X_n^{m} \sim 
    p\!\left(X_n | \theta_{1:n}^{m},L_{1:n}^{m},Z_{1:n}\right)$,
    \item {Sample the association variables:} \\$    \theta_n^{m} \sim 
    p\!\left(\theta_n | \theta_{1:n-1}^{m},L_{1:n-1}^{m},L_n^{m},X_n^{m},Z_{1:n}\right)$.
\end{enumerate}
The conditional density for sampling~$X_n$ is
\vspace{-0.5em}
\begin{align}\label{eq:gibbs ref x}
&p(X_n | \theta_{1:n}^{m},L_{1:n}^{m},Z_{1:n}) 
\propto
\prod_{i=1}^{K_n^{m}} 
\mathcal{N}(X_{n,i}; \mu^{m}_{n|n,i}, \Sigma^{m}_{n|n,i}),\\[-2.1em]\notag
\end{align}
and the posterior parameters $(\mu^{m}_{n|n,i}, \Sigma^{m}_{n|n,i})$ are obtained using the standard KF update equations as in \eqref{eq:rb_xn_update2_ln}.

Given the updated state sample~$X_n^{m}$, the association vector~$\theta_n$ is drawn from
\vspace{-0.5em}
\begin{align}\notag
p(\theta_n | \theta_{1:n-1}^{m},L_{1:n-1}^{m},L_n^{m},X_n^{m},Z_{1:n})
&= \prod_{j=1}^{M_n} p(\theta_{n,j} | Z_{n,j}, X_n^{m}),\\[-2.1em]\notag
\end{align}
which factorises across measurements, enabling independent and parallel updates 
for each~$\theta_{n,j}$ using \eqref{marginal assc likelihood poisson2}.

\section{Partition-based approximation: STARSP}
\label{sec:partition-posterior}
\ql{As object cardinality and association ambiguity grow, the joint label--association history becomes increasingly high-dimensional and multimodal. Under a finite Monte Carlo budget, complete-history particles can represent only a limited number of cross-label combinations, which reduces the effectiveness of the backward-history update. To improve scalability, we propose STARSP (STARS with a partition prior), which yields a
factorised Step~1 update that can be sampled in parallel across labels, while retaining the Rao--Blackwellisation of STARS.
}

\vspace{-0.5em}
\subsection{Partition approximation}
\label{sec:partition_approx}
Recall that, under the Rao--Blackwellised formulation, STARS represents the posterior at time $n-1$ by samples
$\{(\theta_{1:n-1}^{(p)},L_{1:n-1}^{(p)})\}_{p=1}^{N_p}$,
while the continuous object states are represented analytically by their RB filtering parameters. These complete-history particles retain the joint historical dependence across labels induced by the association uncertainty. For the forward recursion, however, the past association variables do not enter directly: the prediction of each surviving label is determined by its RB filtering parameters, while the label transition is determined by the terminal label set $L_{n-1}^{(p)}$. Thus, after Step~1 selects  particle $p$, the past information entering Steps~2--3 is carried through
$L_{n-1}^{(p)}$ and $\{(\mu_{n|n-1,\ell}^{(p)},\Sigma_{n|n-1,\ell}^{(p)})\}_{\ell\in L_{n-1}^{(p)}}$.

In STARS, these terminal quantities are inherited jointly from the same retained particle $p$, thereby preserving the empirical cross-label dependence represented by the complete-history particles. STARSP retains the same RB forward propagation but relaxes this common-particle coupling. Rather than requiring all labels to inherit their Rao--Blackwellised components from the same retained particle, STARSP approximates the joint empirical representation by the product of its per-label empirical marginals, allowing each label to select its component independently.
\ql{Consequently, different labels may inherit Rao--Blackwellised components from different retained particles, and the resulting collection need not correspond to any single retained global association history. The complete global histories remain part of the STARS representation of joint historical dependence, whereas STARSP approximates this dependence when constructing the terminal quantities used by the forward recursion. We formalise this independent component selection using a per-label selector variable $J_\ell$.}

Let $\mathcal L_{n-1}^{E}
=\bigcup_{p=1}^{N_p}L_{n-1}^{(p)}$
denote the set of labels represented by the retained samples. For each
$\ell\in\mathcal L_{n-1}^{E}$, define
\[ \mathcal P_\ell = \left\{ p\in\{1,\ldots,N_p\}:\ell\in L_{n-1}^{(p)}\right\}, \qquad r_\ell := \frac{|\mathcal P_\ell|}{N_p},\]
where $\mathcal P_\ell$ is the set of retained samples supporting label $\ell$ and $r_\ell$ is its empirical existence probability.

\ql{For each $\ell\in\mathcal L_{n-1}^{E}$, we introduce one selector variable $J_\ell\in\{0\}\cup\mathcal P_\ell$,
where $J_\ell=0$ denotes that $\ell$ is absent at time $n-1$, while $J_\ell=p\in\mathcal P_\ell$ selects the Rao--Blackwellised component for $\ell$ from retained sample $p$. The empirical per-label marginal distribution induced by the retained samples is therefore}
\begin{equation}
\ql{
\widetilde p(J_\ell|Z_{1:n-1})
=
\begin{cases}
1-r_\ell, & J_\ell=0,\\[1mm]
\dfrac{r_\ell}{|\mathcal P_\ell|}, & J_\ell\in\mathcal P_\ell.
\end{cases}}
\label{eq:starsp_per_label_marginal}
\end{equation}

\ql{Writing
$J_{n-1}=(J_\ell)_{\ell\in\mathcal L_{n-1}^{E}}$, the partition approximation is}
\begin{equation}
\ql{
\widetilde p(J_{n-1}|Z_{1:n-1})
= \prod_{\ell\in\mathcal L_{n-1}^{E}}
\widetilde p(J_\ell|Z_{1:n-1}).}
\label{eq:starsp_partition_q}
\end{equation}
\ql{The previous-time label set induced by $J_{n-1}$ is
$L_{n-1}(J_{n-1})=
\left\{\ell\in\mathcal L_{n-1}^{E}:J_\ell\neq0
\right\}$.
If $J_\ell=p\neq0$, the corresponding predictive Gaussian parameters $(\mu_{n|n-1,\ell}^{(p)},\Sigma_{n|n-1,\ell}^{(p)})$ are obtained from \eqref{eq:predicted mean conv}. For a given selector configuration, let $L_n^{s}=L_n\cap L_{n-1}(J_{n-1})$ and
$L_n^{b}=L_n\setminus L_{n-1}(J_{n-1})$. 
Thus, the predictive density is}
\begin{align}
&\ql{\widetilde p
(X_n|L_n,J_{n-1},Z_{1:n-1})}
\notag\\
&\ql{=
\prod_{\ell\in L_n^{s}}
\mathcal N\!\left(
X_{n,\ell};
\mu_{n|n-1,\ell}^{(J_\ell)},
\Sigma_{n|n-1,\ell}^{(J_\ell)}
\right)
\prod_{\ell\in L_n^{b}}p_0(X_{n,\ell}).}
\label{eq:starsp_predictive_density}
\end{align}
\ql{The resulting STARSP joint distribution under the partition approximation is }
\begin{align}
&\ql{\widetilde p
(X_n,\theta_n,L_n,J_{n-1}|Z_{1:n})}
\notag\\
&\ql{\propto
p(Z_n|\theta_n,X_n,M_n)\,
p(\theta_n|L_n,M_n)\,
p\!\left(L_n|L_{n-1}(J_{n-1})\right)}
\notag\\
&\qquad\ql{\times
\widetilde p
(X_n|L_n,J_{n-1},Z_{1:n-1})
\widetilde p
(J_{n-1}|Z_{1:n-1}).}
\label{eq:starsp_joint}
\end{align}
\ql{The only approximation relative to STARS is the product-form replacement of the joint retained-particle representation by \eqref{eq:starsp_partition_q}; the Rao--Blackwellised state propagation itself is unchanged. Marginalising $J_{n-1}$ in
\eqref{eq:starsp_joint} gives the STARSP approximation to the
current filtering posterior.}

\begin{algorithm}[t]
\caption{STARSP Step~1 at outer iteration $m$}
\label{alg:STARSP_step1}
\small
Given $(L_n^{m-1},X_n^{m-1})$ and per-label RB components
at time $n-1$. Set
$\mathcal S=L_n^{m-1}\cap\mathcal L_{n-1}^{E}$,
$\mathcal R=\mathcal L_{n-1}^{E}\setminus\mathcal S$.

\textbf{For each} $\ell\in\mathcal S$ \textbf{do}:\\
Sample $J_\ell=p\in\mathcal P_\ell$ with weights
\[
w_\ell^{(p)}=\mathcal N\!\left(X_{n,\ell}^{m-1};\mu_{n|n-1,\ell}^{(p)},\Sigma_{n|n-1,\ell}^{(p)}\right),
\qquad
p\in\mathcal P_\ell.
\]

\textbf{For each} $\ell\in\mathcal R$ \textbf{do}:\\
Set $J_\ell=0$ with probability
\[
\frac{1-r_\ell}
{(1-r_\ell)+r_\ell(1-p_s)}.
\]
Otherwise, sample $J_\ell$ uniformly from $\mathcal P_\ell$.

Return $J_{n-1}^{m}$ and the induced label set
$L_{n-1}(J_{n-1}^{m})$.
\end{algorithm}

\subsection{Inference of STARSP}
\label{sec:partition_inference}

\ql{STARSP retains the three-step blocked structure of STARS. Step~1 updates the per-label selectors $J_{n-1}$; conditional on these selectors, Step~2 updates $(\theta_n,L_n,X_n)$ using the same RJMCMC update as STARS; and Step~3 applies the same local Gibbs refinement.}

\subsubsection*{Step~1 update}

At outer iteration $m$, Step~1 samples the per-label selectors
$J_{n-1}$ conditional on the current-time state
$(\theta_n^{m-1},L_n^{m-1},X_n^{m-1})$.
\ql{As shown in Appendix~C, the
conditional distribution
$\widetilde p\!\left(J_{n-1}|\theta_n^{m-1},L_n^{m-1},X_n^{m-1},Z_{1:n}\right)$ factorises over $\ell\in\mathcal L_{n-1}^{E}$. Hence the selectors can be sampled independently and in parallel according to Algorithm~\ref{alg:STARSP_step1}.}

\ql{For each $J_\ell^{m}=p\neq0$, the corresponding predictive parameters $(\mu_{n|n-1,\ell}^{(p)},\Sigma_{n|n-1,\ell}^{(p)})$ are retained for the subsequent updates. For
$\ell\in\mathcal S$, the Gaussian weights in Algorithm~\ref{alg:STARSP_step1} favour RB components that are more consistent with the current state $X_{n,\ell}^{m-1}$; for
$\ell\in\mathcal R$, the two possibilities correspond to absence at time $n-1$ or existence at time $n-1$ followed by death before time $n$.}

\subsubsection*{Step~2 update}
\ql{Conditional on the Step~1 draw $J_{n-1}^{m}$, the current-time
conditional of \eqref{eq:starsp_joint} is}
\begin{align}
&\widetilde p\!\left(
\theta_n,L_n,X_n|
J_{n-1}^{m},Z_{1:n}
\right)
\notag\\
&\propto
p(Z_n|X_n,\theta_n,M_n)\,
p(\theta_n|L_n,M_n)\,
p\!\left(
L_n|L_{n-1}(J_{n-1}^{m})
\right)
\notag\\
&\qquad\times
\widetilde p\!\left(
X_n|L_n,J_{n-1}^{m},Z_{1:n-1}
\right).
\label{eq:starsp_forward_conditional}
\end{align}

\ql{Equation~\eqref{eq:starsp_forward_conditional} has the same functional form as the STARS Step~2 conditional in
\eqref{eq:forward-conditional}. Hence STARSP uses the same persistent RJMCMC kernel, with the previous-time label set $L_{n-1}^{m}$ replaced by $L_{n-1}(J_{n-1}^{m})$ and, for each selected previous label $\ell$, the predictive parameters replaced by} $\left(\mu_{n|n-1,\ell}^{(J_\ell^{m})},
\Sigma_{n|n-1,\ell}^{(J_\ell^{m})}
\right).$

\ql{The selected predictive component is retained for every $J_\ell^{m}\neq0$, including labels not currently contained in $L_n^{m-1}$. Apart from these substitutions, the birth/death proposals, association proposal, acceptance probability, and early-termination construction are unchanged from STARS.}

\subsubsection*{Step~3 update}
\ql{Step~3 follows STARS directly. Conditional on
$(L_n^{m},\theta_n^{m},J_{n-1}^{m})$, the continuous-state
conditional remains Gaussian and is updated using the same KF equations, with the predictive parameters selected in Step~1. Given the updated state, the association variables are sampled from the same conditional distribution in \eqref{marginal assc likelihood poisson2}. Thus, STARSP changes only the representation and Step~1 selection of the past-dependent
RB components, while the computational form of Steps~2--3 remains unchanged.}

 \begin{figure*}[htp!]
    \centering
    \includegraphics[width=0.85\linewidth]{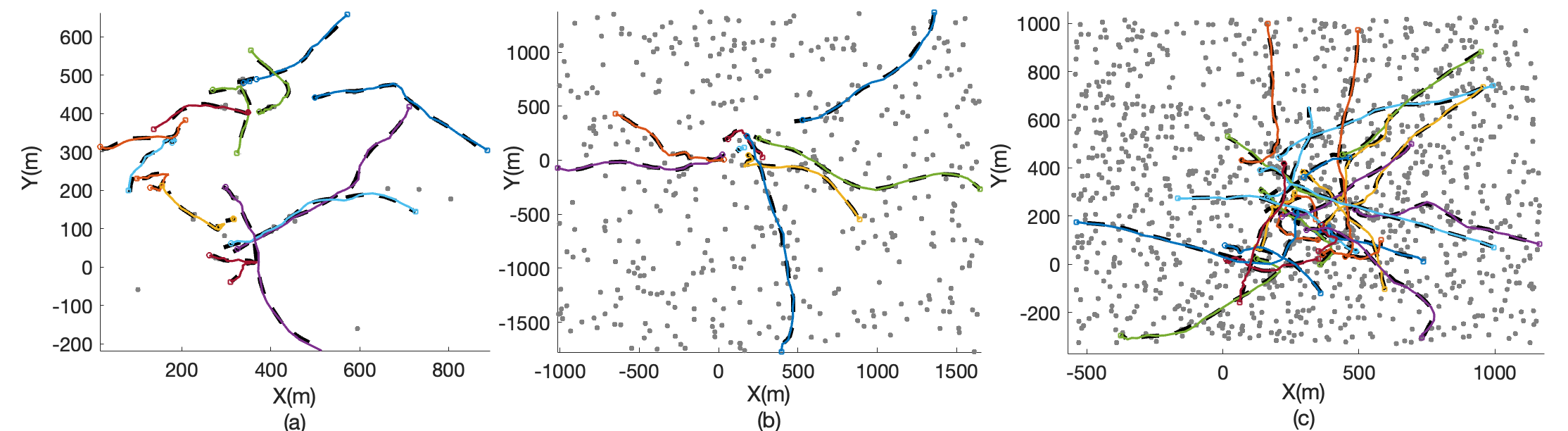}
    \caption{One example MC run from (a) Data 1; (b) Data 2; (c) Data 3; 
    grey dots are measurements at one time step (n=10); black dashed lines are ground truth locations and colored lines are estimated locations from STARS over 30 time steps.}
    \label{fig:trackmeas}
    \vspace{-.5em}
\end{figure*}

\begin{figure*}
       \centering
    \includegraphics[width=0.85\linewidth]{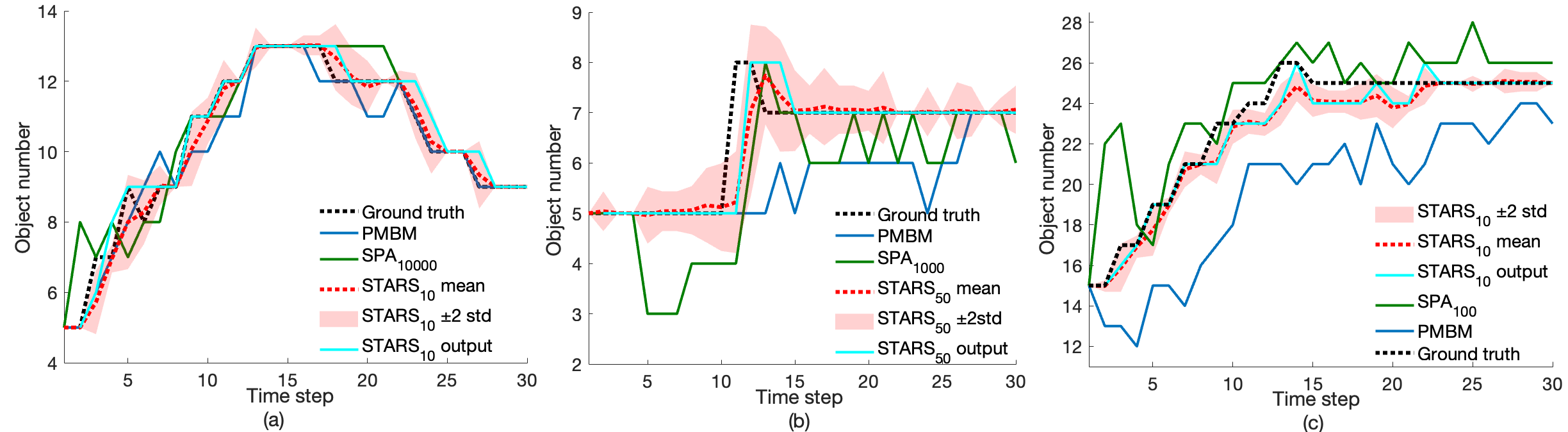}
    \caption{Ground truth and estimates of object number for the same MC run as in Fig. \ref{fig:trackmeas} from (a) Data 1; (b) Data 2; (c) Data 3; 
    For STARS, the red dotted curve is the particle mean object number (with shaded band showing $\pm2$ standard deviations across $N_p$ samples). STARS output is a point estimate obtained by thresholding marginal existence probabilities at 0.2.}
    \label{fig:targetnumber}
    \vspace{-0.1em}
\end{figure*}
%$\hat L_n=\{\ell: r_{\ell,n}>0.2\}$.

\section{Results}
This section evaluates the proposed STARS-based trackers on a variety of multi-object tracking tasks, benchmarking against state-of-the-art methods, including the PMBM filter~\cite{granstrom2019poisson} and the SPA-based tracker~\cite{meyer2021scalable}, in terms of tracking accuracy and computational efficiency under moderate to severe clutter and varying object densities.
\ql{Beyond tracking performance, we analyse the algorithmic design of the proposed sampler, including its mixing behaviour and sampling efficiency, and assess the contributions of the birth-proposal design and blocked sampling structure through controlled comparisons with alternative proposals and the earlier RJ-SMCMC scheme~\cite{li2023scalable}}.
We further investigate the partition approximation and quantify the benefits of the STARSP-based tracker in high-dimensional regimes. 
Finally, in Section~\ref{sec:shapeest}, we demonstrate how the proposed framework can be extended to a more challenging real-world extended-object tracking task requiring joint inference of object number, kinematic states, and time-varying object shapes, using a maritime radar dataset with complex vessel interactions, and spatially non-uniform clutter.

\vspace{-0.8em}
\subsection{General Parameter Settings and Performance Metric}
\label{sec:model_parameters}
In all simulated datasets, we consider objects evolving in a two-dimensional surveillance region according to a near constant-velocity (NCV) model. We set
\begin{equation}\label{eq:ncv}
    F = I_2 \otimes
\begin{bmatrix}
1 & \tau \\
0 & 1
\end{bmatrix},
\qquad
P = I_2 \hspace{-0.2em}\otimes \hspace{-0.2em}
Q
\begin{bmatrix}
\tau^3/3 & \tau^2/2 \\
\tau^2/2 & \tau
\end{bmatrix},
\end{equation}
where $Q$ is the process-noise intensity and $\otimes$ denotes the Kronecker product. We set the sampling interval to $\tau=1$. Different values of $Q$ are used across datasets to evaluate performance under different levels of motion uncertainty and manoeuvrability. For all compared methods, the object birth zone is set to the entire surveillance region.

We use the generalised optimal sub-pattern assignment (GOSPA) metric~\cite{rahmathullah2017generalized} to evaluate tracking accuracy, with order $p=1$, $\alpha=2$, and distance cut-off $c=100$. GOSPA decomposes the tracking error into localisation, false-object, and missed-object components; lower values indicate better tracking performance. 
For comparison with methods that return point estimates, we compute GOSPA for the proposed trackers using point estimates extracted by thresholding the marginal existence probabilities at $0.2$.
To evaluate computational efficiency, we also report the average CPU time per time step, averaged over MC runs for each method. All timings are measured on a laptop with an Apple M1 Pro processor.

\ql{For the compared methods, the parameters of both PMBM and SPA were selected by preliminary tuning while also considering computational efficiency, following \cite{granstrom2019poisson,meyer2021scalable}. For PMBM, DBSCAN uses 50 distance thresholds equally spaced between 1 and 50 for Data~1--3, whereas thresholds between 5 and 20 with a spacing of 5 are used for the maritime data in Section~\ref{sec:shapeest}. The maximum number of assignments in Murty's algorithm is set to 20, and the maximum number of global hypotheses is 100. The detection probability is $0.99$, and the ellipsoidal gating probability is $0.999$. The pruning thresholds for global hypotheses and Bernoulli components are $10^{-2}$ and $10^{-3}$, respectively. For STARS, DBSCAN is used only to construct the informed birth-proposal components, with a single distance threshold of 10 used for all datasets. DBSCAN is not essential to STARS and can be replaced by other clustering schemes, e.g., \cite{li2026model}. For experiments in Section \ref{sec:fixedshape}, \ref{sec:result partition} and \ref{sec:shapeest}, STARS-based methods use 10 burn-in iterations,  $M_{\mathrm{RJ}}=50$ inner RJMCMC iterations, two Gibbs-refinement steps, and the optional local Gibbs update in Step 2(c) is performed once after each RJ--MH update. The sample size of STARS-based methods in Section \ref{sec:result partition} and \ref{sec:shapeest} are 50 and 20, respectively. For SPA, the object-declaration threshold is $0.5$, the pruning threshold is $10^{-3}$, and the number of iterations is set to 3.}

\vspace{-0.7em}
\subsection{Tracking Accuracy and Computation Speed Comparison}
\label{sec:fixedshape}
We first consider scenarios with {known} object extents in Section~\ref{sec:fixedshape} to isolate shape-estimation effects, allowing a clear comparison of the tracking accuracy. We evaluate the proposed STARS-based trackers under three simulated scenarios with increasing levels of difficulty, characterised by different object cardinalities, clutter densities, motion uncertainties, and measurement accuracies. All results are averaged over 100 MC runs per dataset, each consisting of 30 time steps. For each dataset, model parameters are fixed across MC runs, while new realisations of object trajectories, cardinalities, and cluttered measurements are generated independently across runs from the model, enabling evaluation across diverse tracking scenes. In both Table \ref{tb:results} and Fig. \ref{fig:targetnumber}, the subscripts of STARS/STARSP indicate the sample size. For SPA, we also consider different sample sizes, indicated by the subscript.

\begin{table}[tp!]
\color{black}
\centering
\caption{Performance comparison. CPU time and GOSPA are averaged over all time steps and Monte Carlo runs.}
\vspace{-0.5em}
\setlength{\tabcolsep}{4pt}
\begin{tabular}{c | c | c c c c c}
\toprule
Data & Method & CPU (s) & GOSPA & Localisation & False & Missed \\
\midrule
\multirow{5}{*}{1}
& $\text{STARS}_{10}$  & \textbf{0.1} & \textbf{41.8 $\pm$ 6.3} & 34.4 & 4.5 & 3.0 \\
& $\text{STARSP}_{10}$ & \textbf{0.1} & 43.5 $\pm$ 7.5 & 34.3 & 5.9 & 3.3 \\
& PMBM                  & \textbf{0.1} & 52.1 $\pm$ 12.0 & 37.0 & 3.7 & 11.4 \\
& SPA$_{1000}$          & 0.4 & 55.7 $\pm$ 10.7 & 43.6 & 8.5 & 3.6 \\
& SPA$_{10000}$         & 2.3 & 49.1 $\pm$ 8.1 & 38.3 & 6.4 & 4.4 \\
\midrule
\multirow{7}{*}{2}
& $\text{STARS}_{10}$  & \textbf{0.3} & 55.1 $\pm$ 17.2 & 34.1 & 8.1 & 12.9 \\
& $\text{STARS}_{50}$  & 1.0 & 50.2 $\pm$ 14.4 & 34.3 & 8.9 & 7.0 \\
& $\text{STARSP}_{10}$ & \textbf{0.3} & 54.7 $\pm$ 18.1 & 34.1 & 7.8 & 12.9 \\
& $\text{STARSP}_{50}$ & 0.7 & \textbf{48.6 $\pm$ 11.9} & 34.6 & 8.9 & 5.1 \\
& PMBM                  & 1.2 & 80.3 $\pm$ 41.5 & 31.8 & 2.3 & 46.2 \\
& SPA$_{100}$           & 2.7 & 130.1 $\pm$ 37.3 & 55.7 & 16.5 & 57.9 \\
& SPA$_{1000}$          & 13.6 & 75.3 $\pm$ 24.3 & 46.0 & 11.0 & 18.3 \\
\midrule
\multirow{6}{*}{3}
& $\text{STARS}_{10}$  & \textbf{0.9} & 126.7 $\pm$ 16.8 & 96.4 & 4.8 & 25.5 \\
& $\text{STARS}_{20}$  & 2.8 & 121.6 $\pm$ 13.8 & 95.7 & 4.6 & 21.3 \\
& $\text{STARSP}_{10}$ & \textbf{0.9} & 120.9 $\pm$ 15.8 & 95.2 & 4.6 & 21.1 \\
& $\text{STARSP}_{20}$ & 1.3 & \textbf{118.2 $\pm$ 14.5} & 94.4 & 4.9 & 18.9 \\
& PMBM                  & 33.8 & 235.6 $\pm$ 37.1 & 109.7 & 8.5 & 117.4 \\
& SPA$_{100}$           & 66.1 & 281.2 $\pm$ 45.0 & 171.6 & 34.9 & 74.7 \\
\bottomrule
\end{tabular}
\label{tb:results}
\end{table}

\subsubsection{Moderate Clutter with Low Object Rates ($4$--$15$ objects)}
In Data~1 and Data~2, we evaluate all compared methods under moderately heavy clutter and a low object-generated measurement rate. The object Poisson rate is set to $3$ for both datasets. The clutter intensity is $1\times10^{-5}$ per unit area for Data~1 and $5\times10^{-5}$ for Data~2; the resulting clutter rate varies with the surveillance area and ranges from $5$--$20$ for Data~1 and $70$--$550$ for Data~2 across the 100 MC runs. Fig.~\ref{fig:trackmeas}(a)--(b) shows representative measurements from the two datasets, with Data~2 exhibiting much denser clutter.
The NCV parameters in \eqref{eq:ncv} are $Q=9$ for Data~1 and $Q=100$ for Data~2. The measurement-noise covariance is $R_{n,k}=25I$ for Data~1 and $R_{n,k}=100I$ for Data~2, where $I$ denotes the two-dimensional identity matrix. Therefore, Data~2 has less accurate measurements and greater motion-model uncertainty, leading to greater trajectory variability and a higher data association uncertainty. In both datasets, the number of objects varies over time, as shown in Fig.~\ref{fig:targetnumber}(a)--(b).

Fig.~\ref{fig:trackmeas} examines representative single-run results, where for both datasets, STARS closely follows the true object locations. This behaviour is also reflected in Fig.~\ref{fig:targetnumber}, where STARS provides a more stable estimate of the object cardinality. In contrast, PMBM tends to underestimate the number of objects, while SPA exhibits larger fluctuations.
These differences become particularly pronounced when the object-generated measurement rate is low relative to the clutter rate. With an object Poisson rate of $3$, some objects generate few or even no measurements at individual time steps. Under the heavier clutter of Data~2, object-generated measurements are therefore difficult to distinguish from clutter, resulting in a potentially multimodal posterior and leading to missed or false estimates for PMBM and SPA. In contrast, STARS remains robust under these conditions and additionally provides uncertainty quantification, as illustrated by the confidence bands for the estimated object number in Fig.~\ref{fig:targetnumber}.
These qualitative observations are consistent with the Monte Carlo results in Table~\ref{tb:results}. Overall, the proposed STARS-based methods achieve lower GOSPA errors than PMBM and SPA while maintaining comparable, or lower, computational cost. Moreover, increasing the number of samples in STARS yields consistent performance improvements, demonstrating a favourable trade-off between tracking accuracy and computational efficiency.

\subsubsection{Very Heavy Clutter ($15$--$30$ objects)}
Data~3 is more computationally demanding due to the higher-dimensional object state and heavier clutter. 
This is illustrated in Fig.~\ref{fig:trackmeas}(c), where the clutter is noticeably denser than in Fig.~\ref{fig:trackmeas}(a)--(b). 
Specifically, up to 30 objects can be present simultaneously, with object Poisson rate $8$. The clutter intensity is $5\times10^{-4}$ per unit area, yielding clutter rates ranging from $736$ to $2665$ across the 100 MC runs.
Relative to Data~1, we use larger process and measurement uncertainties, with $Q=25$ and $R_{n,k}=100I$, further increasing association ambiguity.

Fig.~\ref{fig:trackmeas}(c) and Fig.~\ref{fig:targetnumber}(c) show that STARS remains closely aligned with the true trajectories and object cardinality, whereas PMBM and SPA exhibit much larger cardinality-estimation errors. This is consistent with Table~\ref{tb:results}, where the STARS-based methods achieve the lowest GOSPA errors at substantially lower computational cost. In contrast, PMBM and SPA incur much larger GOSPA errors and higher runtimes, making the computational advantage of the proposed methods particularly pronounced. These results demonstrate the scalability of the proposed samplers in this high-cardinality, heavy-clutter setting without the sharp increase in computational cost observed for the competing methods.

\begin{figure}[t]
    \centering
    \includegraphics[width=1\linewidth]{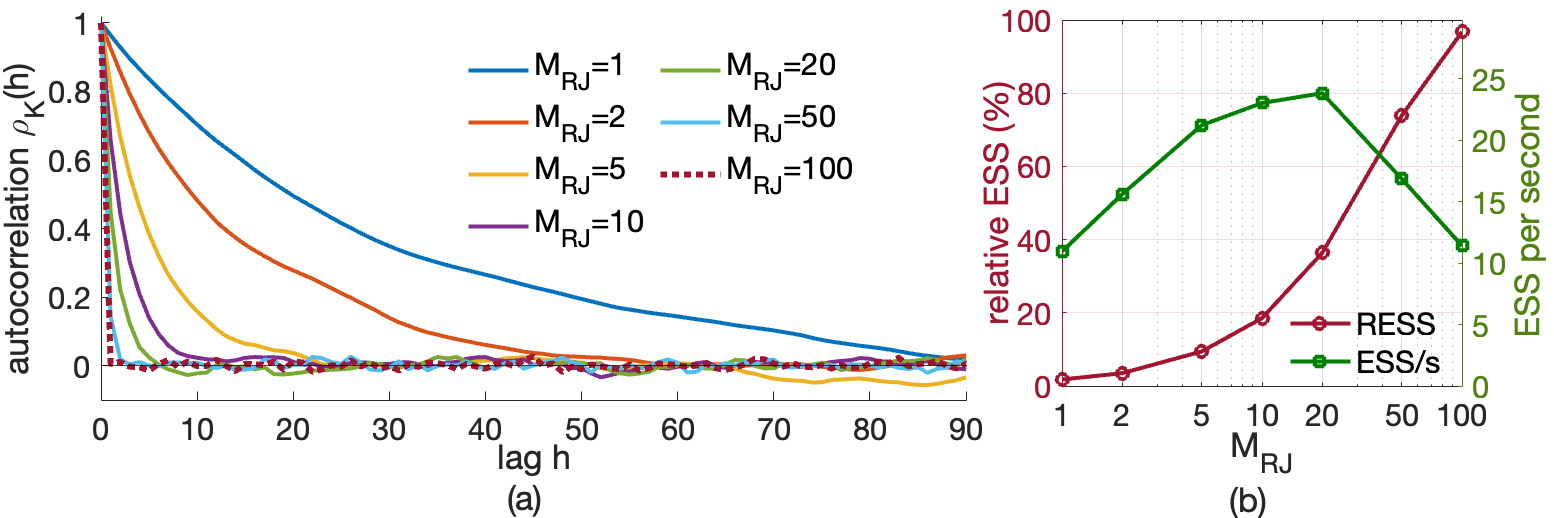}
    \caption{\ql{
    Effect of the inner iterations $M_{\mathrm{RJ}}$ on mixing and sampling efficiency. 
    (a) Autocorrelation of the sampled cardinality $K_n$ for different $M_{\mathrm{RJ}}$ (faster decay is better). (b) Relative ESS and ESS per second  (larger is better).}
    }
    \label{fig:mrj_mixing}
    \vspace{-1em}
\end{figure}

\begin{figure}
    \centering
    \includegraphics[width=.9\linewidth]{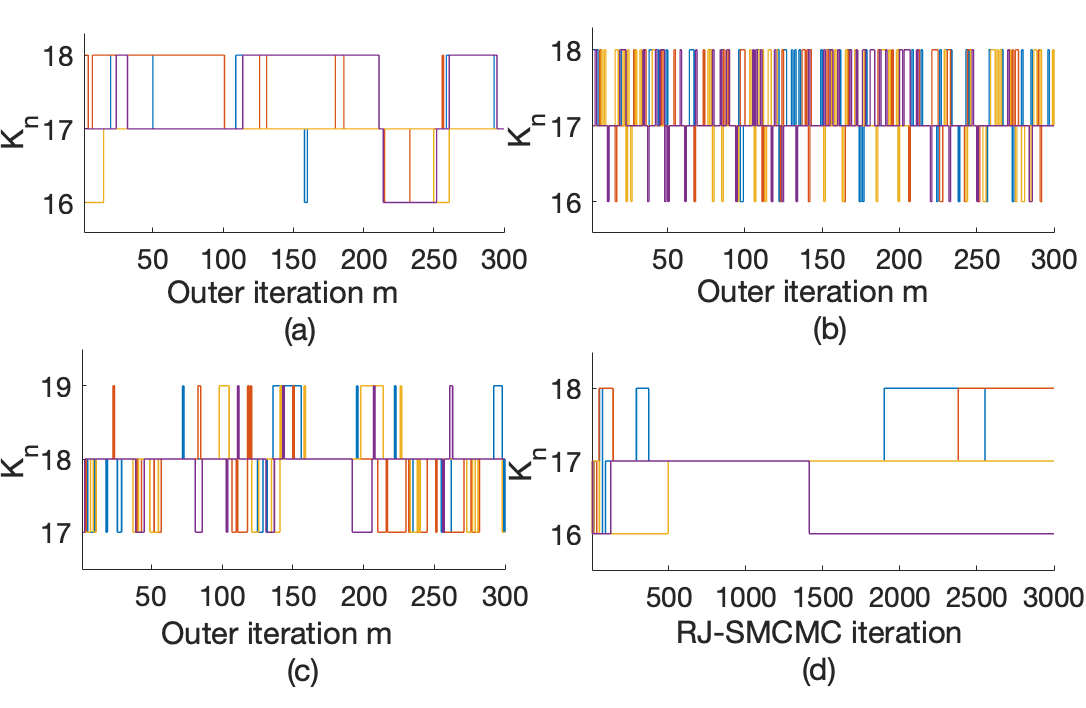}
    \caption{\ql{Cardinality traces for (a) STARS,  $M_{\mathrm{RJ}}=1$; (b) STARS, $M_{\mathrm{RJ}}=50$; (c) STARS-U, $M_{\mathrm{RJ}}=50$; and (d) RJ-SMCMC. The four colours denote four independent chains.}}
    \label{fig:cardinality_traces}
\end{figure}

\subsection{\ql{Mixing Efficiency and Choice of $M_{\mathrm{RJ}}$}}
\label{sec:mrj_mixing}

\ql{We further investigate the effect of the number of inner RJMCMC iterations, $M_{\mathrm{RJ}}$, on the trans-dimensional mixing behaviour and computational efficiency of STARS. We fix the sampler at the representative time step $n=10$ of Data~3, corresponding to a challenging high-clutter case in which the true object cardinality changes from 20 to 18. The particle approximation at $n=9$ is generated once and shared by all subsequent diagnostic runs, ensuring that the different settings are compared under the same initial configuration. For each $M_{\mathrm{RJ}}\in\{1,2,5,10,20,50,100\}$, four independent chains are run, with 10 burn-in iterations and 300 samples retained from each chain. The effect of $M_{\mathrm{RJ}}$ is first examined by the cardinality $K_n=|L_n|$, which directly reflects the trans-dimensional birth-death exploration of STARS. }

\ql{The mixing behaviour is quantified by the autocorrelations in Fig.~\ref{fig:mrj_mixing}(a), whose decay becomes progressively faster as $M_{\mathrm{RJ}}$ increases. Autocorrelations are pooled across the four chains: each chain is centred on the grand mean over all chains, lag-$h$ products are summed within each chain and then across chains, and the result is normalised by the total sum of squared deviations from the grand mean. In particular, for $M_{\mathrm{RJ}}=50$ and $100$, the samples become nearly decorrelated after only a few outer iterations, with limited further improvement from $50$ to $100$. We therefore use $M_{\mathrm{RJ}}=50$ for results in Table \ref{tb:results}. We can see more directly from Fig.~\ref{fig:cardinality_traces}(a)--(b) that the chains are sticky at $M_{\mathrm{RJ}}=1$, indicating relatively slow mixing, whereas with $M_{\mathrm{RJ}}=50$, transitions between competing cardinalities occur much more frequently.}

\ql{Fig.~\ref{fig:mrj_mixing}(b) further reports the relative effective sample size (RESS). The ESS represents the equivalent number of independent samples after accounting for MCMC autocorrelation~\cite{geyer1992practical}, while RESS expresses the ESS as a percentage of the retained samples. A larger RESS indicates better mixing, with $100\%$ corresponding to effectively independent samples. Fig.~\ref{fig:mrj_mixing}(b) shows that the RESS increases monotonically with $M_{\mathrm{RJ}}$, confirming that larger $M_{\mathrm{RJ}}$ improves mixing. This, however, comes at increased cost. Fig.~\ref{fig:mrj_mixing}(b) therefore reports ESS per second, obtained by normalising the ESS by total runtime. The resulting computation--mixing trade-off shows that increasing $M_{\mathrm{RJ}}$ eventually yields diminishing gains in effective sampling relative to its additional computational cost. Consequently, $M_{\mathrm{RJ}}$ can be selected according to the desired balance between mixing quality and computational budget.}

\begin{figure}
    \centering
    \includegraphics[width=0.95\linewidth]{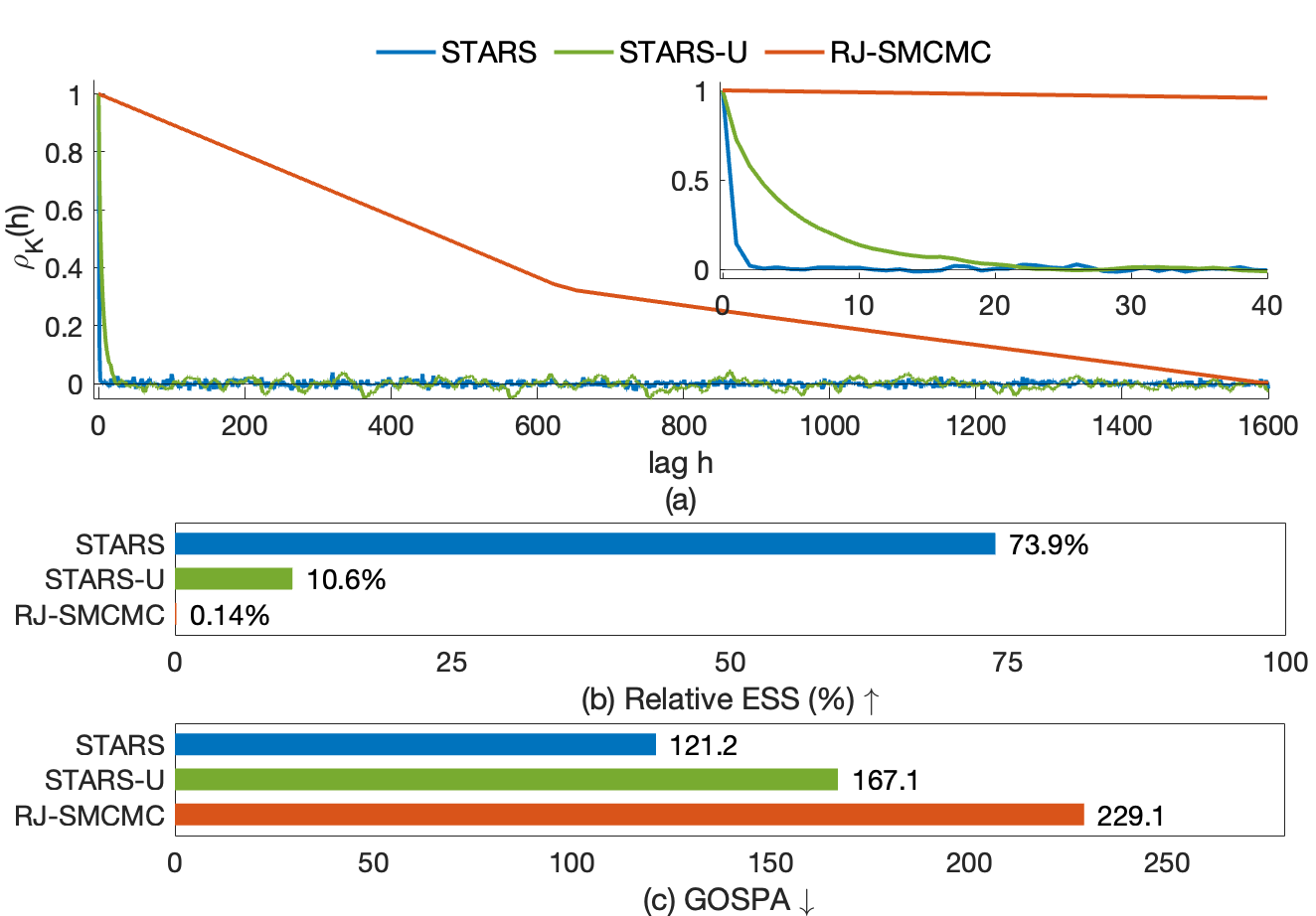}
    \caption{\ql{Comparison of STARS (clustering-informed birth proposal), STARS-U (uniform measurement-wise birth proposal), and RJ-SMCMC~\cite{li2023scalable} with a joint proposal at time step 10. (a) Autocorrelation of the sampled cardinality $K_n$; the inset shows lags $0$--$40$. (b) Relative ESS (higher is better). (c) Tracking accuracy measured by GOSPA (lower is better).}}
    \label{fig:sampler_comparison}
    \vspace{-1em}
\end{figure}

\begin{figure}
    \centering
    \includegraphics[width=1\linewidth]{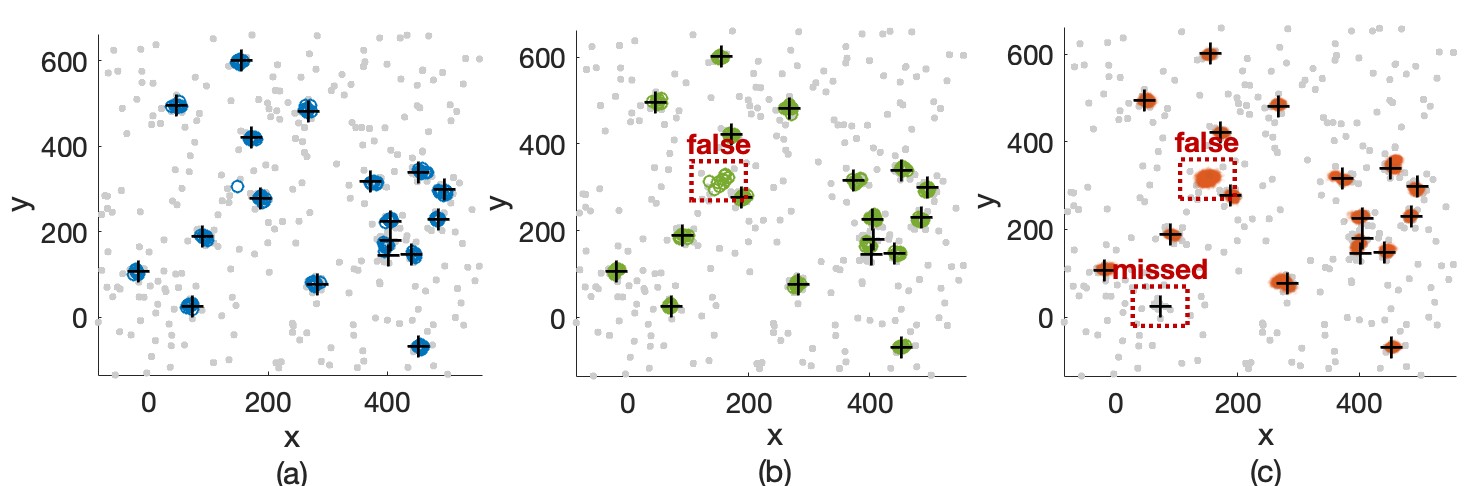}
    \caption{\ql{Estimates at time step 10 for (a) STARS, (b) STARS-U, and (c) RJ-SMCMC. Coloured circles are estimate samples, black plus signs are ground-truths, and grey dots are clutter.}}
    \label{fig:proposal_positions}
    \vspace{-.5em}
\end{figure}

\subsection{\ql{Analysis of the Proposal and Sampler Structure}}

We next investigate the contributions of the informed birth proposal and the blocked conditional structure of STARS under the same Data~3 at $n=10$. 
\textcolor{red}{The default STARS with the clustering-informed birth proposal in Section~\ref{sec:candidate-births} is compared with STARS-U, which uses a uniform measurement-wise birth proposal while retaining all other sampling steps and the acceptance ratio form. Specifically, each measurement defines an equally weighted Gaussian birth-candidate component from which the new-object state is sampled. 
As different candidate-label sets may induce different priors(Appendix~A) and hence different target posteriors, the comparison assesses the overall benefits of the clustering-informed
birth-candidate construction.}
Both STARS variants use $M_{\mathrm{RJ}}=50$. We additionally compare with the RJ-SMCMC sampler~\cite{li2023scalable}, which employs a joint reversible-jump proposal rather than the blocked conditional construction used by STARS.

\ql{To capture the longer-range autocorrelation exhibited by RJ-SMCMC, we use longer chains with 2500 samples per chain after 100 burn-in iterations for the mixing diagnostics in Fig.~\ref{fig:sampler_comparison}(a)--(b). The same chain length is used for STARS and STARS-U to enable a direct comparison in these diagnostics.  Fig.~\ref{fig:sampler_comparison}(a) shows that the autocorrelation of STARS falls close to zero within only a few lags. STARS-U exhibits a slower decay, but still mixes considerably faster than RJ-SMCMC. This ordering is also reflected in Fig.~\ref{fig:sampler_comparison}(b), where STARS achieves substantially higher RESS than both STARS-U and RJ-SMCMC, demonstrating  the benefits of the informed birth proposal and the proposed sampler structure for chain mixing.}

\ql{These benefits are also reflected in tracking accuracy, as shown in Fig.~\ref{fig:sampler_comparison}(c). All three methods are initialised from the same posterior at $n=9$. For Fig.~\ref{fig:sampler_comparison}(c) and  Fig.~\ref{fig:proposal_positions}, STARS and STARS-U use only 10 retained samples with the settings in Table~\ref{tb:results}, compared with 2500 samples for RJ-SMCMC. Despite this much smaller sample size, both achieve lower GOSPA, with STARS giving the lowest error. Fig.~\ref{fig:proposal_positions} further illustrates the corresponding estimation errors: STARS-U introduces a false detection, whereas RJ-SMCMC exhibits both a false detection and a missed object.}

\begin{figure}
    \centering
    \includegraphics[width=0.9\linewidth]{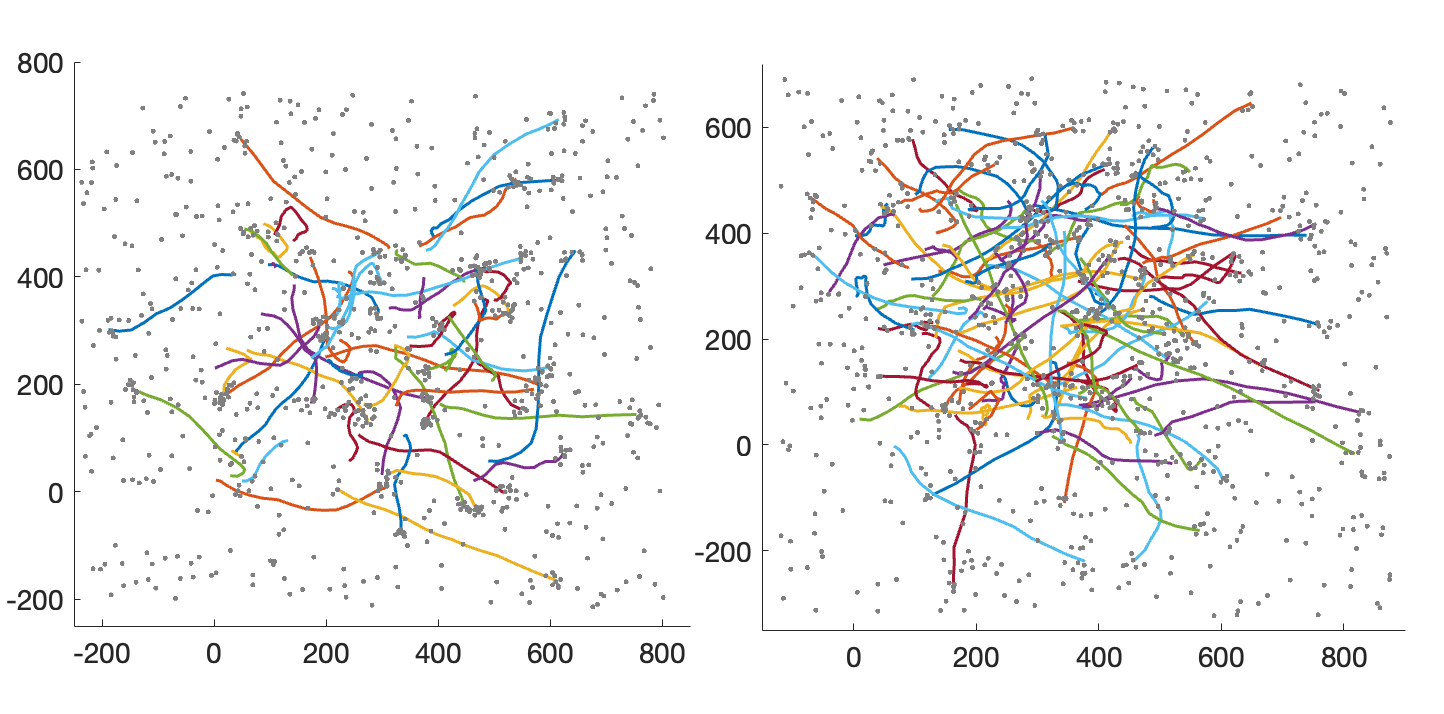}
    \caption{Object tracks and measurements for Cases~1 and 2; coloured lines denote ground-truth tracks and grey dots denote measurements at one representative time step.}
    \label{fig:tracks and measurements par}
    \vspace{-1.1em}
\end{figure}

\begin{figure}
    \centering
    \includegraphics[width=0.9\linewidth]{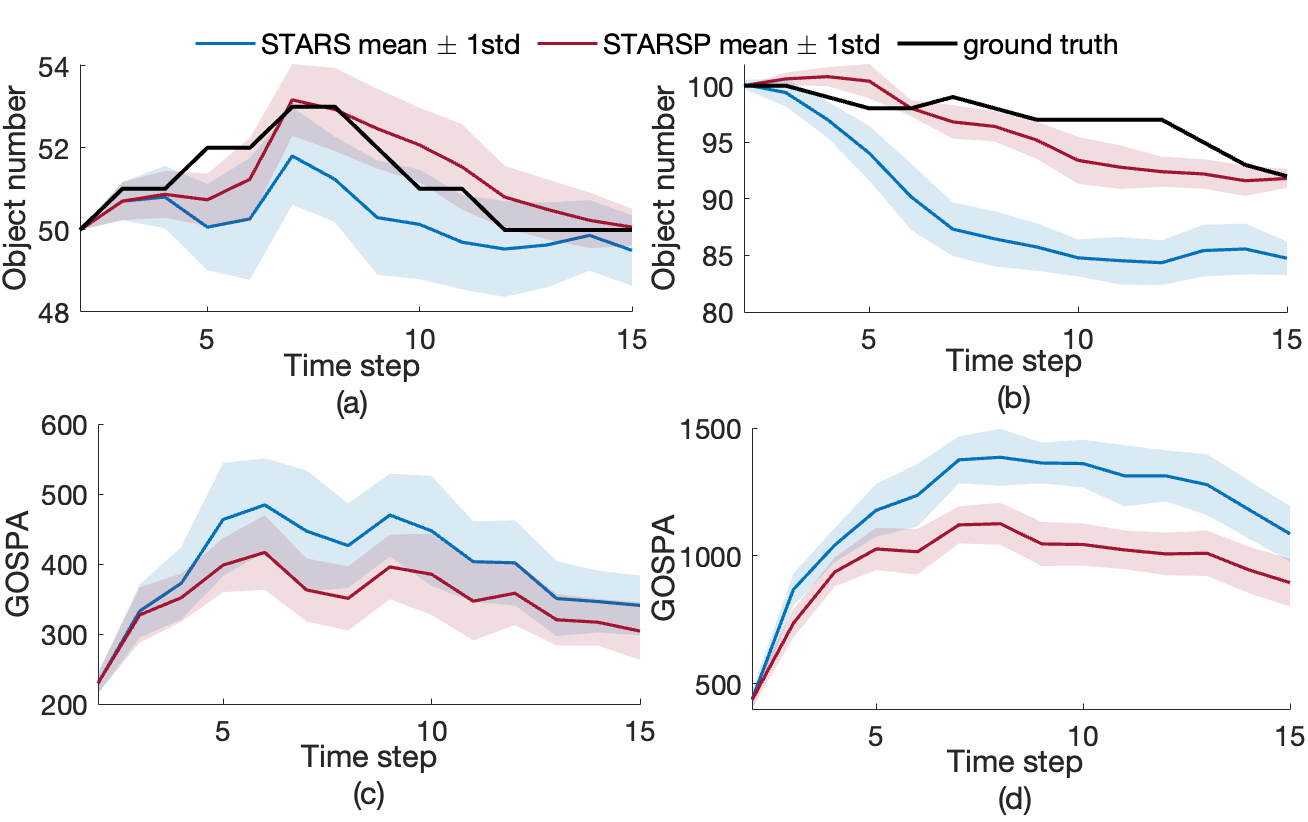}
    \caption{Object number over time for (a) Case~1 and (b) Case~2; GOSPA over time for (c) Case~1 and (d) Case~2. Lines and shaded areas denote the mean and $\pm1$ standard deviation of the cardinality and GOSPA over 30 MC runs.}
    \label{fig:partition}
    \vspace{-.5em}
\end{figure}

\vspace{-0.5em}
\subsection{Performance Analysis of the Partition Prior}
\label{sec:result partition}

We next evaluate the proposed STARSP tracker in Section~\ref{sec:partition-posterior} against STARS under both moderate and high cardinalities in heavy clutter. The aim is to assess the benefit of incorporating the partition prior in high-dimensional object spaces, where combinatorial complexity increases rapidly with the numbers of objects and measurements, particularly when the Monte Carlo sample budget is limited for computational efficiency.

In the simpler Data~1 scenario, where both object cardinality and clutter density are relatively low, STARSP does not improve on STARS at the same number of Gibbs iterations, as the approximation introduced by the partition prior can offset its potential benefit. As object cardinality and association uncertainty increase in Data~2 and Data~3, however, STARSP consistently improves on STARS at matched numbers of Gibbs iterations. These results suggest that the partition prior becomes increasingly beneficial as the problem dimension grows, by reducing cross-label dependence in the predictive approximation and the corresponding combinatorial burden.

To investigate this behaviour further, we consider two additional high-cardinality scenarios. Case~1 contains approximately 50 objects, while Case~2 increases the average object cardinality to approximately 100. The ground-truth cardinality over 15 time steps for both cases is shown in Fig.~\ref{fig:partition}(a)--(b). Apart from the object number, both scenarios share identical settings: the object Poisson rate is $5$, and the clutter intensity is $5\times10^{-4}$ per unit area. The model parameters are $Q=25$ and $R_{n,k}=100\text{I}$. The ground-truth trajectories and measurements at a representative time step are shown in Fig.~\ref{fig:tracks and measurements par}. Both cases exhibit dense object configurations under heavy clutter, with Case~2 providing a more challenging high-cardinality setting containing many closely spaced objects. Results are averaged over 30 MC runs for each scenario, with trajectories and model settings fixed across runs while measurement realisations are independently resampled. 

Fig.~\ref{fig:partition}(a)--(b) shows the cardinality-estimation results. In Case~1, both methods track the true cardinality reasonably well despite the low object-generated measurement rate relative to the clutter level, with STARSP exhibiting lower variability and closer agreement with the ground truth. In Case~2, STARS increasingly underestimates the object count as time progresses. Fig.~\ref{fig:partition}(c)--(d) show that STARSP consistently achieves lower GOSPA error than STARS across time. The improvement is modest in Case~1, and substantially more pronounced in Case~2 as the object cardinality increases. Overall, these results indicate that the partition prior is particularly effective in high-cardinality regimes, delivering improved accuracy while operating under a limited Monte Carlo budget.

\vspace{-.5em}
\subsection{Object Shape Estimation: Real Maritime Dataset}
\label{sec:shapeest}

We finally consider the full extended-object setting, in which both kinematics and object shape are inferred jointly. The corresponding modelling assumptions, implementation details, and derivations are given in Appendix~D.

\begin{figure}[tp!]
    \centering
    \includegraphics[width=0.9\linewidth]{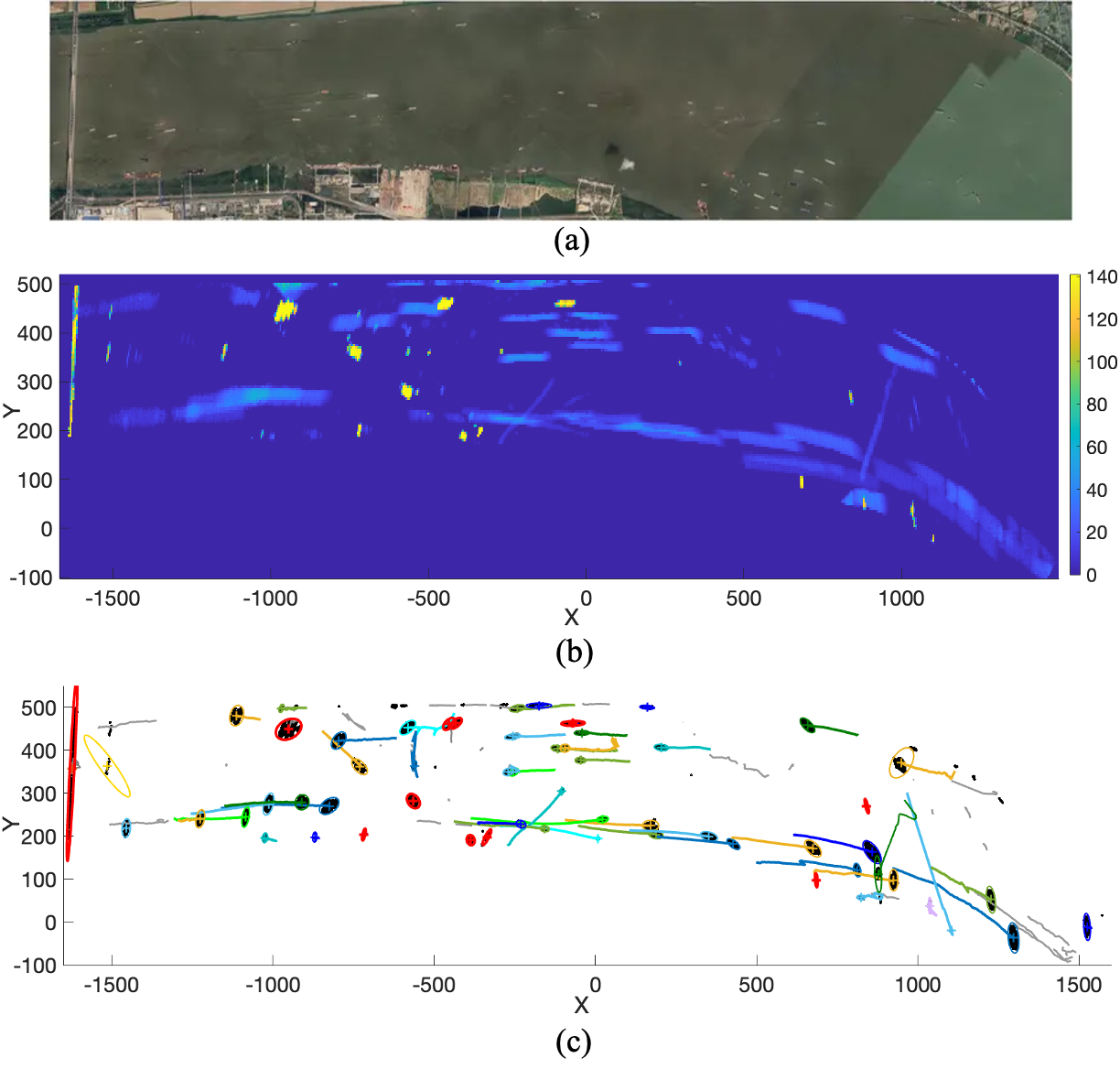}
    \caption{Maritime dataset. (a) Satellite map of the test site. (b) Raw radar measurement-occupancy map; high-occupancy regions indicate persistent returns. (c) STARS estimates at time frame 140: coloured ellipses denote estimated extents and curves denote estimated trajectories; grey curves are previously existing tracks and black dots are radar measurements. Red denotes near-static objects, such as bridge returns or buoys.}
    \label{fig:shipsite}
    \vspace{-1.5em}
\end{figure}

We evaluate STARS on a real-world maritime surveillance scenario based on radar measurements collected over a busy inland-waterway segment with dense commercial traffic. Fig.~\ref{fig:shipsite}(a) shows a site map of the monitored region. The dataset comprises 140 time frames with an average of 4018 detections per frame, arising from both moving vessels and persistent static returns, including the bridge in the top-left region of Fig.~\ref{fig:shipsite}(a), anchored vessels, buoys, and shoreline infrastructure. Consequently, the observations exhibit spatially non-homogeneous clutter and intermittent vessel detections, while the number of moving objects varies over time and vessels undergo frequent close-proximity interactions, including crossing and overtaking events.
Fig.~\ref{fig:shipsite}(b) shows a measurement-occupancy map that provides a qualitative reference for persistent static structure and helps interpret the estimated objects. The map is constructed by counting the number of frames in which each grid cell contains at least one detection. High-occupancy regions correspond to persistent returns, particularly along the riverbanks and near the bridge.

Fig.~\ref{fig:shipsite}(c) shows the STARS output at the representative final frame $t=140$, with the inferred object extents and labelled trajectories overlaid on the raw radar point cloud. A lightweight post-processing step is additionally used to flag objects with negligible displacement over time as near-static, which are highlighted in red in Fig.~\ref{fig:shipsite}(c). Comparing Fig.~\ref{fig:shipsite}(c) with (b), these red static estimates align closely with the high-occupancy regions of the measurement-occupancy map. Fig.~\ref{fig:shipsite}(c) also shows that the inferred shapes are well supported by the local measurement geometry, and the estimated trajectories follow the main traffic flow patterns (light blue) visible in the occupancy map in (b). These estimated static components can also be leveraged to construct a data-driven clutter map, which may be reused as an informative prior in subsequent tracking tasks.

\begin{figure}[tp!]
    \centering
    \includegraphics[width=0.9\linewidth]{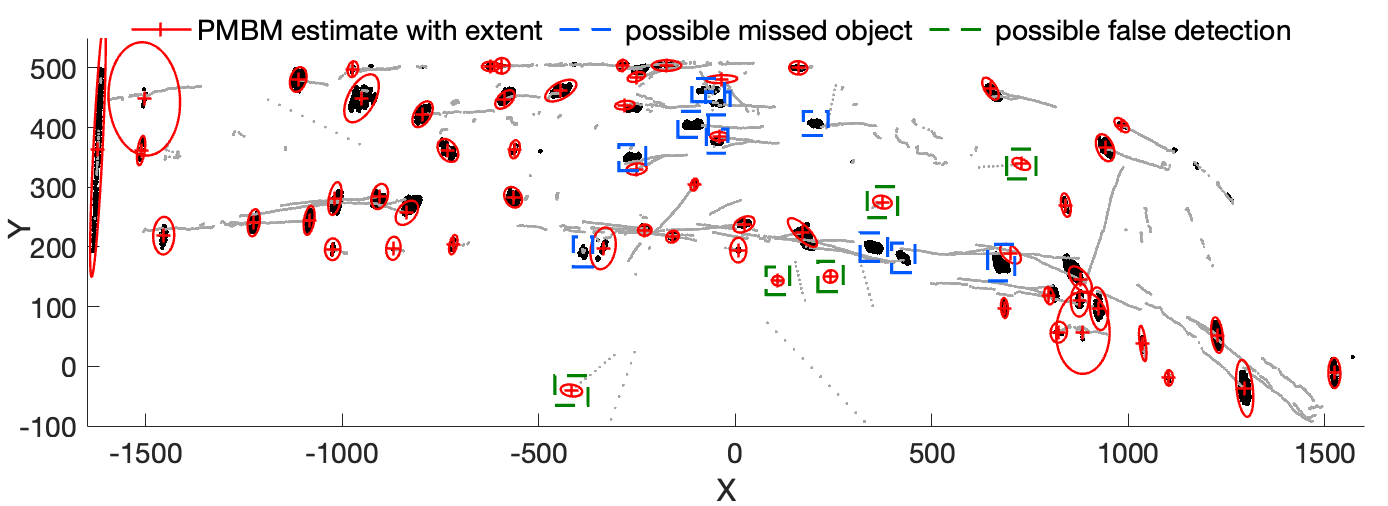}
    \caption{\ql{PMBM estimates; detections (black), estimated object locations (red pluses), extents (red ellipses), and estimates from earlier times (grey).  Blue and green boxes flag possible misses and false estimates.}}
    \label{fig:shippmbm}
    \vspace{-1.5em}
\end{figure}

\ql{
For comparison, Fig.~\ref{fig:shippmbm} shows the PMBM estimates on the same harbour data; SPA is not included because it exceeded the available memory on the laptop used here. Ground truth is unavailable for this dataset; however, the measurement pattern reveals several likely missed and false estimates. As in Fig.~\ref{fig:shippmbm}, the blue boxes contain dense detection clusters without corresponding PMBM estimates, suggesting missed objects, whereas the green boxes indicate estimates whose extents lie over open water and, upon inspection, contain no detections over several consecutive time steps, suggesting false estimates. Nevertheless, many dense vessel returns are covered by PMBM estimates with plausible extents. Finally, the PMBM implementation in~\cite{granstrom2019poisson} provides object estimates without labelled trajectories; the grey markers therefore denote PMBM estimates but cannot be linked into tracks, whereas STARS provides labelled trajectories directly.
}

\vspace{-0.5em}
\section{Conclusion}
This paper presents a practical and scalable STARS tracking framework for Bayesian multi-object tracking in cluttered environments. While developed in the context of tracking, the trans-dimensional blocked Gibbs construction provides a general inference mechanism for hierarchical models involving coupled discrete and continuous latent variables, in which vanilla joint RJMCMC proposals may exhibit poor mixing. The flexible sampling framework naturally extends to richer object and measurement models, including more expressive extent representations, and additional sensing modalities such as Doppler features. Future work will explore these modelling extensions and develop probabilistic partitioning schemes that preserve dependencies between strongly interacting tracks while decoupling weakly coupled components, \ql{and conduct quantitative validation on real-world datasets}.

% \vspace{-10pt}
% \newpage

\bibliographystyle{IEEEtran}
\bibliography{./IEEEabrv,IEEEexample}

\clearpage
\twocolumn[
\begin{center}
{\LARGE \bfseries Supplementary Material:\\ Scalable Multi-object Tracking with STARS: 
A Structured Trans-dimensional Rao-Blackwellised Gibbs Sampler }\\
\vspace{1.5em}
\large Qing~Li, Runze~Gan, Sara Wade, Víctor Elvira,  and Simon~J.~Godsill
\end{center}
\vspace{2\baselineskip}
]
\appendices

\section{Prior over Birth Labels}\label{app:birth prior}
This appendix provides additional detail on the birth--label prior used in the label transition model.

At time $n$, let $\{(n,1),\dots,(n,C_{\max})\}$ denote the candidate birth index set, where
$C_{\max}$ is its size (e.g., one may take $C_{\max}=M_n$, the number of measurements at time $n$, or another
application-specific maximum).
Recall $L_n^{b}$ is the selected birth label set and  $B_n := |L_n^{b}|$ is its cardinality.
Conditioned on $B_n=k$, all subsets of size $k$ are assumed equally likely:
\vspace{-0.5em}
\begin{align}
&P(L_n^{b}=S | B_n=k)=\frac{1}{\binom{C_{\max}}{k}}, \\[-0.3em]\notag
&S\subseteq \{(n,1),\dots,(n,C_{\max})\},\ |S|=k.\\[-2em]\notag
\end{align}
We choose a cardinality prior of the form
\begin{align}\notag
P(B_n=m)=\frac{\binom{C_{\max}}{m}\,\mathrm{Pois}(m;\lambda_b)}{Z_b},
 m\in\{0,1,\dots,C_{\max}\},\\[-2em]\notag
\end{align}
with normalising constant
\begin{align}\label{eq:app-Zb}
Z_b
&
%= \sum_{m=0}^{C_{\max}} \binom{C_{\max}}{m}\,\mathrm{Pois}(m;\lambda_b)
 = \sum_{m=0}^{C_{\max}} \binom{C_{\max}}{m}\,e^{-\lambda_b}\,\frac{\lambda_b^{m}}{m!}.\\[-2em]\notag
\end{align}
Then, for any $S\subseteq \{(n,1),\dots,(n,C_{\max})\}$ with $|S|=k$,
the marginal prior for the birth label set is
\begin{align}
P(L_n^{b}=S)
&= \sum_{m=0}^{C_{\max}}
   P(L_n^{b}=S | B_n=m)\,P(B_n=m) \notag\\
&= P(L_n^{b}=S | B_n=k)\,P(B_n=k) \notag\\
&= \frac{1}{\binom{C_{\max}}{k}}\,
    \frac{\binom{C_{\max}}{k}\,\mathrm{Pois}(k;\lambda_b)}{Z_b} \notag\\
&= \frac{\mathrm{Pois}(k;\lambda_b)}{Z_b}.
\label{eq:app-Lnb-marginal}\\[-2em]\notag
\end{align}
Thus, all label subsets with the same cardinality share equal prior probability, and the prior depends on $|L_n^{b}|$.

\section{Derivations of Rao-Blackwellised Scheme}\label{app:rb derivation}
In the following, we present the detailed derivations of each Gaussian component.

First, \(p(X_n | \theta_{1:n}^{(p)}, L_{1:n}^{(p)}, Z_{1:n})\) can be derived from the previous step as
\begin{align}\label{eq:prediction_ln}
& p(X_n | \theta_{1:n}^{(p)}, L_{1:n}^{(p)}, Z_{1:n})\\\notag
&\propto 
p(Z_n | X_n, \theta_n^{(p)}, M_n) \,
p(X_n | L_{1:n}^{(p)}, \theta_{1:n-1}^{(p)}, Z_{1:n-1}).
\end{align}
Assuming a Gaussian initial prior and the linear-Gaussian transition densities 
defined in~\eqref{eq:transition-full-index}, 
the predicted density $p(X_n | L_{1:n}^{(p)}, \theta_{1:n-1}^{(p)}, Z_{1:n-1})$ has the closed form:
%\vspace{-0.5em}
\begin{align}\notag
&p(X_n | L_{1:n}^{(p)}, \theta_{1:n-1}^{(p)}, Z_{1:n-1}) =
\int p(X_n | X_{n-1}, L_n^{(p)}, L_{n-1}^{(p)})\\ \notag
& \qquad\qquad\qquad\quad \times  
p(X_{n-1} | L_{1:n-1}^{(p)}, \theta_{1:n-1}^{(p)}, Z_{1:n-1}) \, dX_{n-1}\\\notag
&= \hspace{-0.3em}
\prod_{i \in \mathcal{K}_n^{b,(p)}} \hspace{-0.5em}
\mathcal{N}(X_{n,i}; \mu_b, C_b)\hspace{-0.5em}
\prod_{k \in \mathcal{K}_n^{s,(p)}}\hspace{-0.3em}
\mathcal{N}(X_{n,k}; 
\mu_{n|n-1,k}^{(p)}, 
\Sigma_{n|n-1,k}^{(p)})
\\&=\prod\nolimits_{i=1}^{K_n^{(p)}}\mathcal N(X_{n,i};\mu_{n|n-1,i}^{(p)}, \Sigma_{n|n-1,i}^{(p)}) \label{eq:app pred meancov}\\[-2.2em]\notag
\end{align}
where the sets 
\(\mathcal{K}_n^{b,(p)} = \{i : L_{n,i}^{(p)} \in L_n^{b,(p)}\}\) 
and 
\(\mathcal{K}_n^{s,(p)} = \{k : L_{n,k}^{(p)} \in L_n^{s,(p)}\}\)
correspond to new-born and surviving objects, respectively. $K_n^{(p)} = |L_n^{(p)}|$.
The last line in \eqref{eq:app pred meancov} is rewritten as in \eqref{eq:transition_densities_prediction_ln}--\eqref{eq:predicted mean conv} for notational compactness.

The marginal posterior in \eqref{eq:prediction_ln} therefore has the form
\begin{align}
&p(X_n | \theta_{1:n}^{(p)}, L_{1:n}^{(p)}, Z_{1:n})\\\notag
&\propto
\prod_{i=1}^{K_n^{(p)}}
\prod_{j \in \Theta_n^{i,(p)}}
p(Z_{n,j} | X_{n,i}, R_{i})
\;
\mathcal N(
X_{n,i};
\mu_{n|n-1,i}^{(p)},
\Sigma_{n|n-1,i}^{(p)})\\[-0.5em]\notag
    &\propto 
    \prod_{i=1}^{K_n^{(p)}} 
    \mathcal{N}(\tilde{Z}_n^{i}; H X_{n,i}, \tilde{R}_i)\,
    \mathcal{N}(X_{n,i}; \mu_{n|n-1,i}^{(p)}, \Sigma_{n|n-1,i}^{(p)})\\\notag
    &\propto 
    \prod_{i=1}^{K_n^{(p)}} 
    \mathcal{N}(X_{n,i}; \mu_{n|n,i}^{(p)}, \Sigma_{n|n,i}^{(p)}),\\[-2.2em]\notag
\end{align}
where $\Theta_n^{i,(p)} = \{ j | j \in \{1,\dots,M_n\},\, 
\theta_{n,j}^{(p)} = i \}$ 
denotes the index set of measurements associated with object $i$,
and $|\cdot|$ denotes set cardinality. Assuming
conditionally independent Gaussian measurement noise with common covariance
$R_i$ for $j\in\Theta_n^{i,(p)}$,
the likelihood $\mathcal{N}({\Tilde{Z}_{n}^i};H X_{n,i},\Tilde{R_{i}})$ is obtained by the product formula for multiple multivariate Gaussians %\cite{bromiley2003products}
\begin{align}
    \Tilde{Z}_n^{i} &= \frac{1}{|\Theta_n^{i,(p)}|}\sum_{j \in \Theta_n^{i,(p)}} Z_{n,j}, \qquad
    \Tilde{R}_i = \frac{1}{|\Theta_n^{i,(p)}|} R_i.\\[-2.2em]\notag
\end{align}
The KF updates the parameters as follows
\vspace{-0.5em}
\begin{align}
\mu_{n|n,i}^{(p)}
&=
\mu_{n|n-1,i}^{(p)}
+
K_{n,i}^{(p)}
\big(\tilde Z_n^i - H\mu_{n|n-1,i}^{(p)}\big), \\
\Sigma_{n|n,i}^{(p)}
&=
\big(I-K_{n,i}^{(p)}H\big)
\Sigma_{n|n-1,i}^{(p)},
\\K_{n,i}^{(p)}
&=
\Sigma_{n|n-1,i}^{(p)} H^\top
\big(H\Sigma_{n|n-1,i}^{(p)}H^\top + \tilde R_i\big)^{-1}.
\end{align}
For object $i$ with $\Theta_n^{i,(p)}=\varnothing$, no measurement update is performed, and the posterior is equal to the predictive distribution.

\section{Derivation of the STARSP Step~1 Conditional}
\label{app:step1_partition_derivation}
{\color{black}
At Gibbs iteration $m$, the Step~1 conditional under
\eqref{eq:starsp_joint} is
\begin{align}
&\widetilde p\!\left(
J_{n-1}
|
\theta_n^{m-1},L_n^{m-1},X_n^{m-1},Z_{1:n}
\right)\propto
p\!\left(
L_n^{m-1}|
L_{n-1}(J_{n-1})
\right)
\notag\\
&\times
\widetilde p\!\left(
X_n^{m-1}
|
L_n^{m-1},J_{n-1},Z_{1:n-1}
\right)
\widetilde p\!\left(
J_{n-1}
|
Z_{1:n-1}
\right),
\label{eq:app_starsp_step1_start}
\end{align}
where the measurement likelihood and association-prior terms are constant
with respect to $J_{n-1}$ and are therefore absorbed into the
normalising constant. Consequently, the Step~1 update depends on the
current-time state only through $(L_n^{m-1},X_n^{m-1})$, as used in
Algorithm~\ref{alg:STARSP_step1}.

We have 
$\mathcal S=L_n^{m-1}\cap\mathcal L_{n-1}^{E}$,
$\mathcal R=\mathcal L_{n-1}^{E}\setminus\mathcal S$.
For $\ell\in\mathcal S$, the current label set contains $\ell$, so a valid
transition requires $J_\ell\neq0$. Its survival probability $p_s$ is
constant over all $J_\ell\in\mathcal P_\ell$. For
$\ell\in\mathcal R$, selecting $J_\ell=0$ denotes absence of $\ell$ at
time $n-1$, whereas selecting $J_\ell\in\mathcal P_\ell$ denotes existence
at time $n-1$ followed by death before time $n$, contributing a factor
$1-p_s$. Hence, up to factors independent of $J_{n-1}$,
\begin{align}
&p\!\left(
L_n^{m-1}
|
L_{n-1}(J_{n-1})
\right)
\propto
\prod_{\ell\in\mathcal S}
\mathbf 1\{J_\ell\in\mathcal P_\ell\}
\prod_{\ell\in\mathcal R}
(1-p_s)^{\mathbf 1\{J_\ell\in\mathcal P_\ell\}}
\label{eq:app_starsp_label_factor}
\end{align}

For the fixed current label set $L_n^{m-1}$, and restricting attention to selector configurations with non-zero label-transition probability, we have $J_\ell\neq0$ for every $\ell\in\mathcal S$. The birth-state
factors in \eqref{eq:starsp_predictive_density} are independent of $J_{n-1}$. Hence, the selector-dependent part of the predictive density
reduces to
\begin{align}
&\widetilde p\!\left(
X_n^{m-1}
|
L_n^{m-1},J_{n-1},Z_{1:n-1}
\right)
\notag\\
&\propto
\prod_{\ell\in\mathcal S}
\mathcal N\!\left(
X_{n,\ell}^{m-1};
\mu_{n|n-1,\ell}^{(J_\ell)},
\Sigma_{n|n-1,\ell}^{(J_\ell)}
\right),
\label{eq:app_starsp_predictive_factor}
\end{align}

Using \eqref{eq:starsp_per_label_marginal}--\eqref{eq:starsp_partition_q}, substituting
\eqref{eq:app_starsp_label_factor} and
\eqref{eq:app_starsp_predictive_factor} into
\eqref{eq:app_starsp_step1_start} gives
\begin{align}\label{eq:app_starsp_factorised}
&\widetilde p\!\left(
J_{n-1}
|
\theta_n^{m-1},L_n^{m-1},X_n^{m-1},Z_{1:n}
\right)
\\
&\propto
\prod_{\ell\in\mathcal S}
\left[
\mathbf 1\{J_\ell\in\mathcal P_\ell\}
\frac{r_\ell}{|\mathcal P_\ell|}
\mathcal N\!\left(
X_{n,\ell}^{m-1};
\mu_{n|n-1,\ell}^{(J_\ell)},
\Sigma_{n|n-1,\ell}^{(J_\ell)}
\right)
\right]
\notag\\\notag
&\quad\times
\prod_{\ell\in\mathcal R}
\left[
(1-r_\ell)\mathbf 1\{J_\ell=0\}
+
\frac{r_\ell(1-p_s)}{|\mathcal P_\ell|}
\mathbf 1\{J_\ell\in\mathcal P_\ell\}
\right].
\end{align}

Equation~\eqref{eq:app_starsp_factorised} factorises over
$\ell\in\mathcal L_{n-1}^{E}$. For $\ell\in\mathcal S$, the factor
$r_\ell/|\mathcal P_\ell|$ is common to all
$p\in\mathcal P_\ell$, so normalisation gives weights proportional to
$\mathcal N\!\left(
X_{n,\ell}^{m-1};
\mu_{n|n-1,\ell}^{(p)},
\Sigma_{n|n-1,\ell}^{(p)}
\right)$.

For $\ell\in\mathcal R$, the unnormalised probability of $J_\ell=0$ is
$1-r_\ell$, while the total unnormalised probability of
$J_\ell\in\mathcal P_\ell$ is $r_\ell(1-p_s)$, with equal mass assigned to
each $p\in\mathcal P_\ell$. These are exactly the sampling probabilities
used in Algorithm~\ref{alg:STARSP_step1}.
}

\section{Robust Tracking with Object Shape Estimation}\label{app:shape estimate}
This appendix extends STARS to incorporate unknown, time-varying object shapes (equivalently, unknown measurement covariance for point objects).
For clarity we focus on shape estimation as a representative example to illustrate how such extensions can be incorporated; other quantities (e.g. Poisson rates and clutter maps) can be treated in an analogous way within the same framework with prior e.g., in \cite{li2023adaptive}.

\subsection{Object Shape Model}\label{Object shape model}
We represent the extent (shape) associated with each active label $\ell$ at time $n$ by a $d\times d$ symmetric positive-definite matrix $R_{n,\ell}$, corresponding to an ellipsoidal Gaussian extent. When sensor noise is negligible
relative to the object extent, the likelihood of the $j$-th measurement generated by label $\ell$ is $p(Z_{n,j}|X_{n,\ell},R_{n,\ell})
=\mathcal{N}(Z_{n,j};\,H X_{n,\ell},\,R_{n,\ell})$
consistent with \eqref{measurement model}. Additive sensor noise can be incorporated as in \cite{feldmann2010tracking}.

We assume independent first-order Markov dynamics for shapes across
objects: $p(R_{n,\ell}|R_{1:n-1,\ell})=p(R_{n,\ell}|R_{n-1,\ell})$.
To retain conjugacy under the Gaussian likelihood, we use an inverse
Wishart (IW) prior. For a surviving object,
we choose a transition kernel whose conditional mean preserves the
previous shape, i.e. $\mathbb{E}[R_{n,\ell}|R_{n-1,\ell}]=R_{n-1,\ell}$:
\begin{equation}\label{eq:shape-transition}
p(R_{n,\ell}|R_{n-1,\ell})
=\mathcal{IW}_d(R_{n,\ell};\xi_\ell,
(\xi_\ell-d-1)R_{n-1,\ell}),
\end{equation}
where $\xi_\ell>d+1$ is a user-specified degrees-of-freedom parameter controlling the smoothness of shape evolution.

For newly born objects, we use the IW birth prior
\begin{equation}\label{eq:shape-birth-prior}
p_{0}(R_{n,\ell})
=\mathcal{IW}_d\!\left(R_{n,\ell};\,v_0,\psi_0\right),
\end{equation}
with $v_0>d+1$ and positive definite scale matrix $\psi_0\succ 0$.

The IW density on a $d \times d$ positive-definite matrix $R$ is
\vspace{-0.2em}
\begin{equation}
    \mathcal{IW}_d(R;v, \psi) = \frac{{\det(\psi)}^{\frac{v}{2}}\det(R)^{-\frac{(v+d+1)}{2}}}{2^{\frac{v d}{2}}\Gamma_d(\frac{v}{2})}e^{-\frac{\Tr(\psi R^{-1})}{2}}
  % \mathcal{IW}_d(R;\xi, \psi) \propto  \det(R)^{-(\xi+d+1)/2}\exp{-\frac{1}{2}\Tr(\psi R^{-1})}
\end{equation}

\vspace{-0.6em}
\subsection{Inference Algorithms}
We extend the fast Rao--Blackwellised scheme of
Section~\ref{fast rb} to include the shape estimation.
At time $n$ we target the joint posterior
$p(X_n,\theta_{1:n},L_{1:n},R_{1:n}| Z_{1:n})$ and, after convergence,
retain samples of $(\theta_{1:n},L_{1:n},R_{1:n})$.
Conditional on $(\theta_{1:n},L_{1:n},R_{1:n})$, the kinematic state
posterior $p(X_n| \theta_{1:n},L_{1:n},R_{1:n},Z_{1:n})$
remains tractable via Kalman filtering, yielding a Gaussian-mixture Monte
Carlo approximation as in Section~\ref{fast rb}.
The stationary distribution is
\begin{align}
&p(X_n, L_{1:n}, R_{1:n}, \theta_{1:n} | Z_{1:n}) \label{eq:joint-posterior-ln-shape}\\
&= \frac{
    p\bigl(Z_n | \theta_n, X_n, R_n, M_n\bigr)
}{
    p\bigl(Z_n | Z_{1:n-1}, M_n\bigr)
}
\, p(\theta_n | L_n, M_n)\,
p(L_n | L_{n-1}) \notag\\
& \times
p(R_n | R_{n-1}, L_n, L_{n-1})\,
p\bigl(X_n | \theta_{1:n-1}, L_{1:n}, R_{1:n-1}, Z_{1:n-1}\bigr) \notag\\
& \times
p(\theta_{1:n-1}, L_{1:n-1}, R_{1:n-1} | Z_{1:n-1}). \notag\\[-2em]\notag
\end{align}
where the shape transition factorises over objects as
\begin{align}\label{eq:app shape prior}
&p(R_n | R_{n-1}, L_n, L_{n-1})\\\notag
&=
\Big[\prod_{\ell \in L_n^{b}} p_0(R_{n,\ell})\Big]
\Big[\prod_{\ell \in L_n^{s}} p(R_{n,\ell} | R_{n-1,\ell})\Big].\\[-2em]\notag
\end{align}
Here $L_n^{b}=L_n\setminus L_{n-1}$ and $L_n^{s}=L_n\cap L_{n-1}$ are the newly born and surviving label sets, respectively, and the kernels are given by \eqref{eq:shape-transition} and \eqref{eq:shape-birth-prior}.

At each outer Gibbs iteration $m$, we use the same three-step structure
as Algorithm~\ref{alg:STARS_iteration}:
\begin{enumerate}
\item Backward Gibbs sampling of the past trajectory
$(\theta_{1:n-1},L_{1:n-1},R_{1:n-1})$;
\item \ql{A persistent inner RJMCMC chain, initialised from the current-time state retained from the previous outer Gibbs iteration,} targeting the conditional of current-time variables $(\theta_n,L_n,X_n,R_n)$ given the sampled past;
\item Gibbs refinement over $(X_n,R_n,\theta_n)$.
\end{enumerate}

\subsubsection{Conditional for step 1}
First, we sample the previous path $(\theta_{1:n-1}^{m}, L_{1:n-1}^{m}, R_{1:n-1}^{m})$ from conditional
\vspace{-0.5em}
\begin{align}\notag
&\hspace{-0.2em}p(\theta_{1:n-1},L_{1:n-1},R_{1:n-1}
  | \theta_n^{m-1},L_n^{m-1},R_n^{m-1},X_n^{m-1},Z_{1:n})\\\notag
&\hspace{-0.2em} \propto \sum_{p=1}^{N_p}p(L_n^{m-1} | L_{n-1}^{(p)})p(R_n^{m-1} | R_{n-1}^{(p)},L_{n-1}^{(p)},L_n^{m-1})\\\notag
&\times p(X_n^{m-1} | \theta_{1:n-1}^{(p)},L_{1:n-1}^{(p)},R_{1:n-1}^{(p)},
        L_n^{m-1},Z_{1:n-1})\\\notag
&\times \delta_{(\theta_{1:n-1}^{(p)},L_{1:n-1}^{(p)},R_{1:n-1}^{(p)})}(\theta_{1:n-1},L_{1:n-1},R_{1:n-1})
\\[-2.2em]\notag
\end{align}

\subsubsection{Step 2: Inner RJMCMC chain}
We follow Step~2 of Algorithm~\ref{alg:STARS_iteration} and run an inner
RJMCMC chain targeting the conditional density
\begin{align}\label{eq:forward-conditional-shape}
&p(X_n,L_n,  R_n,\theta_n
  | \theta_{1:n-1}^{m}, L_{1:n-1}^{m}, R_{1:n-1}^{m}, Z_{1:n}) \notag\\
&\quad\propto\;
p(Z_n | X_n, R_n, \theta_n, M_n)\,
p(\theta_n | L_n, M_n)\,
p(L_n | L_{n-1}^{m})\,\notag\\
&\qquad\times
p(R_n | R_{n-1}^{m}, L_n, L_{n-1}^{m})\,\notag\\
&\qquad\times
p(X_n | \theta_{1:n-1}^{m}, L_{1:n-1}^{m}, L_n,
      R_{1:n-1}^{m}, Z_{1:n-1}).\\[-2em]\notag
\end{align}
Denote the inner RJ state by
$U_n^{[r]}=(\theta_n^{[r]},L_n^{[r]},X_n^{[r]},R_n^{[r]})$, $r=0,\ldots,M_{\mathrm{RJ}}$.
Throughout the inner RJMCMC iterations, the sampled past trajectory
$\bigl(\theta_{1:n-1}^{m},L_{1:n-1}^{m},R_{1:n-1}^{m}\bigr)$ from Step~1
is held fixed.

\paragraph{Initialisation}
\ql{As in Section~\ref{sec:rjmcmc chain}, the inner chain starts from the current-time state retained by the outer chain:}
\begin{equation}\notag%\label{eq:persistent-rj-init-shape}
U_n^{[0]}
=(\theta_n^{[0]},L_n^{[0]},X_n^{[0]},R_n^{[0]})
=(\theta_n^{m-1},L_n^{m-1},X_n^{m-1},R_n^{m-1}).
\end{equation}
\paragraph{RJ--MH draws.}
For $r=0,\ldots,M_{\mathrm{RJ}}-1$, we propose a candidate $U_n'=(\theta_n',L_n',X_n',R_n')$ from 
\vspace{-0.5em}
\begin{align}\label{eq:general-proposal-shape}
q(U_n'|U_n^{[r]},Z_n)
&=
p(\theta_n' | X_n',R_n',Z_n)\\\notag
&\quad\times q(X_n',L_n',R_n'|X_n^{[r]},L_n^{[r]},R_n^{[r]},Z_n).
\end{align}
After $M_{\mathrm{RJ}}$ inner iterations, we retain the final inner state
$U_n^{[M_{\mathrm{RJ}}]}$ as the Step~2 output for outer iteration $m$,
i.e.
\[
(\theta_n^{m},L_n^{m},X_n^{m},R_n^{m}) := (\theta_n^{[M_{\mathrm{RJ}}]},L_n^{[M_{\mathrm{RJ}}]},X_n^{[M_{\mathrm{RJ}}]},R_n^{[M_{\mathrm{RJ}}]}).
\]
\ql{As in the fixed-shape formulation, each RJ--MH transition leaves \eqref{eq:forward-conditional-shape} invariant; therefore any finite $M_{\mathrm{RJ}}\geq1$ gives a valid Metropolis-within-Gibbs update, with $M_{\mathrm{RJ}}$ controlling mixing only.}

In the following, we present the proposal design in \eqref{eq:general-proposal-shape}.
First, we choose the association proposal as the exact  $p(\theta_n|X_n,R_n,Z_n)$, analogous to \eqref{eq: q theta}, so that all $\theta_n$-dependent factors cancel
in the RJ-MH ratio. Next, 
the remaining proposal over
$(X_n,R_n,L_n)$ is constructed using reversible birth/death moves,
selected with probabilities $p_{\mathrm{b}}$ and $p_{\mathrm{d}}$.

For the birth move, the candidate birth components are constructed as in
Section~\ref{sec:candidate-births}. For each candidate label, the kinematic proposal uses the Gaussian component $(\mu_\ell,\Sigma_\ell)$ and normalised weight $\widetilde w_\ell^{[r]}$ defined in Section~\ref{sec:Birth death Moves and Acceptance Ratios}. For the corresponding shape component, define
\begin{equation}\label{eq:shape-proposal-component}
g_\ell^m(R)
:=
\begin{cases}
p(R|R_{n-1,\ell}^{m}), & \ell\in L_{n-1}^{m},\\[1mm]
p_0(R), & \ell\notin L_{n-1}^{m}.
\end{cases}
\end{equation}
Thus, a reinstated surviving label is proposed from its shape transition density, whereas a newly born label is proposed from the IW birth prior.
Let $\mathcal{L}_{n}^{\mathcal{B},[r]}$ denote the set of candidate birth labels
available at inner state $[r]$, with normalised weights $\{\widetilde w_\ell^{[r]}\}$.
We propose a label by
\begin{equation}\label{eq:qb-label}
q_{\text{b}}(L_n | L_n^{[r]},Z_n)
=
\sum_{\ell\in \mathcal{L}_{n}^{\mathcal{B},[r]}}
\widetilde w_\ell^{[r]}\,
\delta_{L_n^{[r]}\cup\{\ell\}}(L_n),
\end{equation}
i.e. $\ell'$ is sampled from $\mathcal{L}_{n}^{\mathcal{B},[r]}$ with probability $\widetilde w_{\ell'}^{[r]}$, and
$L_n'=L_n^{[r]}\cup\{\ell'\}$.
Given $L_n'$, we keep all existing components fixed and propose only the new kinematic state and shape:
\begin{align}\label{eq:qb-xr}
&q_{\text{b}}(X_n,R_n | X_n^{[r]},R_n^{[r]},L_n^{[r]},L_n',Z_n)
\\\notag
&=
\delta_{X_n^{[r]}}(X_{n,-\ell'})
\delta_{R_n^{[r]}}(R_{n,-\ell'})
\mathcal{N}(X_{n,\ell'};\mu_{\ell'},\Sigma_{\ell'})
 g_{\ell'}^m(R_{n,\ell'}).
\end{align}
Here $X_{n,-\ell'}$ and $R_{n,-\ell'}$ denote the kinematic-state and shape vectors obtained by removing the components associated with label $\ell'$.
The joint birth proposal for $(X_n',R_n',L_n')$ is the product of \eqref{eq:qb-label} and \eqref{eq:qb-xr}.

For a death move, we select a label $\ell^* \in L_n^{[r]}$ for removal uniformly:
$q_{\text{d}}(\ell^* | L_n^{[r]}) = 1/|L_n^{[r]}|$.
Then, set 
\[
L_n' = L_n^{[r]} \setminus \{\ell^*\},\qquad
X_n' = X_{n,-\ell^*}^{[r]},\qquad
R_n' = R_{n,-\ell^*}^{[r]},
\]
with proposal
\begin{align}\label{eq:qd-xrL}
&q_{\text{d}}(X_n,R_n,L_n | X_n^{[r]},R_n^{[r]},L_n^{[r]},Z_n)\notag\\
&=\sum_{\ell \in L_n^{[r]}}
\frac{1}{|L_n^{[r]}|}
\delta_{L_n^{[r]}\setminus\{\ell\}}(L_n)
\delta_{X_{n,-\ell}^{[r]}}(X_n)
\delta_{R_{n,-\ell}^{[r]}}(R_n).
\end{align}

\paragraph{Acceptance Probability}\label{app:accept-shape}
%Define, relative to $L_{n-1}^m$, the survival and birth sets of the current inner state $L_n^{[r]}$ and proposal $L_n'$ as in \eqref{eq:set label pre}. 
% Define, relative to $L_{n-1}^{m}$, the survival, birth and death sets for
% the current inner state $L_n^{[r]}$ as in \eqref{eq:set label pre}, with
% cardinalities $(S_n^{[r]},B_n^{[r]},D_n^{[r]})$. Analogous sets and
% cardinalities are defined for the proposal $L_n'$.

The RJ--MH acceptance probability for the proposed state
$(X_n',L_n',R_n')$ from $(X_n^{[r]},L_n^{[r]},R_n^{[r]})$ is $\alpha=\min\!\left(1,\rho\right)$
% \begin{align}%\label{eq:alpha-general-shape}
% \alpha
% =
% \min\!\left(1,\rho\right),\\[-2em]\notag
% \end{align}
where using \eqref{eq:forward-conditional-shape} and the choice of association proposal  
$q(\theta_n | X_n,R_n,Z_n)=p(\theta_n |X_n,R_n,Z_n)$, we have
\begin{align}\label{eq:rho-general-shape}
&\rho
=
\frac{p(Z_n | X_n',R_n',M_n)}{p(Z_n | X_n^{[r]},R_n^{[r]},M_n)}\frac{p(R_n' |R_{n-1}^{m},L_n',L_{n-1}^{m})}
     {p(R_n^{[r]} | R_{n-1}^{m},L_n^{[r]},L_{n-1}^{m})}
\notag\\
&\times
\frac{p(X_n' | \theta_{1:n-1}^{m},L_{1:n-1}^{m},L_n',R_{1:n-1}^{m},Z_{1:n-1})}
     {p(X_n^{[r]} | \theta_{1:n-1}^{m},L_{1:n-1}^{m},L_n^{[r]},R_{1:n-1}^{m},Z_{1:n-1})}\frac{p(L_n' | L_{n-1}^{m})}{p(L_n^{[r]} | L_{n-1}^{m})}\notag\\
&\quad\times
\frac{q(X_n^{[r]},R_n^{[r]},L_n^{[r]} | X_n',R_n',L_n',Z_n)}
     {q(X_n',R_n',L_n' | X_n^{[r]},R_n^{[r]},L_n^{[r]},Z_n)}.\\[-2em]\notag
\end{align}
where the marginal likelihood can be evaluated by \eqref{eq:conditional likelihood} using the current shape matrices $R_n$ in the object likelihoods.
The label prior ratio is given
by \eqref{eq:label-prior-ratio-lnb}, and the kinematic transition ratio
factorises as in \eqref{eq:state-ratio-lnb}.

The shape transition ratio can be computed from
\eqref{eq:app shape prior}. However, under our birth/death proposal
design it cancels exactly. Specifically, during trans-dimensional
birth/death moves we keep the shapes of surviving objects fixed and only
introduce (or remove) the shape component associated with the born (or
deleted) label. For a proposed label $\ell$, the shape proposal $g_\ell^m$ in \eqref{eq:shape-proposal-component} is exactly the corresponding single-label factor in the shape transition density: it is $p(R_{n,\ell}|R_{n-1,\ell}^m)$ when $\ell\in L_{n-1}^m$ and $p_0(R_{n,\ell})$ otherwise. Hence, for either a birth or a death move, this factor cancels exactly between the shape transition ratio and the forward/reverse proposal ratio induced by \eqref{eq:qb-xr} and \eqref{eq:qd-xrL}. Consequently, the acceptance ratio reduces to the
no-shape form, with the only modification that the marginal likelihood
depends on $R_n$:
\begin{align}\label{eq:rho-final-shape}
\rho
&=
\frac{p(Z_n | X_n',R_n',M_n)}{p(Z_n | X_n^{[r]},R_n^{[r]},M_n)}\;
\frac{p(L_n' | L_{n-1}^{m})}{p(L_n^{[r]} | L_{n-1}^{m})}\notag\\
&\quad\times
\frac{p(X_n' | \theta_{1:n-1}^{m},L_{1:n-1}^{m},L_n',R_{1:n-1}^{m},Z_{1:n-1})}
     {p(X_n^{[r]} | \theta_{1:n-1}^{m},L_{1:n-1}^{m},L_n^{[r]},R_{1:n-1}^{m},Z_{1:n-1})}\notag\\
&\quad\times
\frac{q(X_n^{[r]},L_n^{[r]} | X_n',L_n',Z_n)}
     {q(X_n',L_n' | X_n^{[r]},L_n^{[r]},Z_n)}.\\[-2em]\notag
\end{align}
The final proposal ratio is therefore exactly the corresponding birth/death ratio in \eqref{eq:proposal_ratio_birth} or \eqref{eq:proposal_ratio_death}.
If accepted, set
$U_n^{[r+1]} = U_n';$
otherwise, retain the current state,
$U_n^{[r+1]} = U_n^{[r]}.$

\subsubsection{Step 3: Gibbs refinement block}
To improve local mixing, we employ a 
Gibbs refinement step that alternates between sampling
$(X_n,R_n,\theta_n)$, conditional on the accepted outer-iteration samples
$\{\theta_{1:n-1}^{m},L_{1:n-1}^{m},R_{1:n-1}^{m},L_n^{m}\}$ obtained from
the inner RJMCMC chain.

As in Section~\ref{sec: Gibbs refinement step}, the full conditionals for
$\theta_n$ and $X_n$ retain the same form as in the fixed-shape case,
with the current shapes $R_n$ entering only through the likelihood and
Kalman updates.

\paragraph{Conditional of $R_n$}
Conditioned on $X_n$, $\theta_{1:n}$, $L_{1:n}$, and $R_{1:n-1}$, the
full conditional of $R_n$ is
\begin{align}\label{eq:conditional-Rn-shape}
&p(R_n | X_n,\theta_{1:n},L_{1:n},R_{1:n-1},Z_{1:n})
\\
&\propto
p(Z_n | X_n,R_n,\theta_n)\,
p(R_n | R_{n-1},L_n,L_{n-1})
\notag\\\notag
&\propto \hspace{-0.3em}
\prod_{\ell\in L_n}\hspace{-0.3em}
\Big[\Big(
\prod_{j\in\Theta_n^\ell}
p(Z_{n,j}|X_{n,\ell},R_{n,\ell})
\Big)p(R_{n,\ell}|R_{n-1},L_n,L_{n-1})
\Big].
\end{align}
Here,
$\Theta_n^\ell
:=\{j\in\{1,\ldots,M_n\}:
\theta_{n,j}>0,\,
L_{n,\theta_{n,j}}=\ell\}$
denotes the set of measurements associated with label $\ell\in L_n$,
and $m_{n,\ell}:=|\Theta_n^\ell|$.
Factors associated with clutter measurements have been omitted because
they do not depend on $R_n$.

The transition or birth prior for $R_{n,\ell}$ can be written as
\begin{equation}\notag
p(R_{n,\ell}|R_{n-1},L_n,L_{n-1})
=
\mathcal{IW}_d\!\left(
R_{n,\ell};
v_{n,\ell}^{\mathrm{prior}},
\psi_{n,\ell}^{\mathrm{prior}}
\right),
\end{equation}
\begin{equation}\notag
(v_{n,\ell}^{\mathrm{prior}},
\psi_{n,\ell}^{\mathrm{prior}})
=
\begin{cases}
\left(
\xi_\ell,
(\xi_\ell-d-1)R_{n-1,\ell}
\right),
& \ell\in L_n^{\mathrm{s}},\\[2mm]
(v_0,\psi_0),
& \ell\in L_n^{\mathrm{b}},
\end{cases}
\end{equation}
with $L_n^{\mathrm{s}}=L_n\cap L_{n-1}$ and
$L_n^{\mathrm{b}}=L_n\setminus L_{n-1}$.

Under the object shape model in Section~\ref{Object shape model}, for each
label $\ell\in L_n$ with $m_{n,\ell}\geq1$, define
\begin{align}
\widetilde Z_n^\ell
&=
\frac{1}{m_{n,\ell}}
\sum_{j\in\Theta_n^\ell} Z_{n,j},
\qquad
\widetilde R_{n,\ell}
=
\frac{1}{m_{n,\ell}}R_{n,\ell},
\notag\\
S_n^\ell
&=
\sum_{j\in\Theta_n^\ell}
\left(Z_{n,j}-\widetilde Z_n^\ell\right)
\left(Z_{n,j}-\widetilde Z_n^\ell\right)^\top.
\end{align}

{\color{black}
Then, the likelihood contribution of the measurements associated with
label $\ell$ can be decomposed as
\begin{align}\label{eq:shape-likelihood-label}
&\prod_{j\in\Theta_n^\ell}
p(Z_{n,j}|X_{n,\ell},R_{n,\ell})=\!\!
\prod_{j\in\Theta_n^\ell}
\mathcal N\!(
Z_{n,j};
HX_{n,\ell},
R_{n,\ell})
\\\notag
&\propto
\mathcal N\!(
\widetilde Z_n^\ell;
HX_{n,\ell},
\widetilde R_{n,\ell})
|R_{n,\ell}|^{\frac{-m_{n,\ell}+1}{2}}
\exp\{
-\frac{1}{2}
\Tr(
S_n^\ell R_{n,\ell}^{-1})
\}.
\end{align}
% \notag\\
% &\qquad\times
Since
$\widetilde R_{n,\ell}^{-1}
=
m_{n,\ell}R_{n,\ell}^{-1}$,
the first Gaussian term can be written directly as a function of
$R_{n,\ell}$ as
\begin{align}\notag
&\mathcal N\!\left(
\widetilde Z_n^\ell;
HX_{n,\ell},
\widetilde R_{n,\ell}
\right)
\propto
|R_{n,\ell}|^{-1/2}
\\\notag
&\times
\exp\!\left\{
-\frac{1}{2}
\Tr\!\left[
m_{n,\ell}
(\widetilde Z_n^\ell-HX_{n,\ell})
(\widetilde Z_n^\ell-HX_{n,\ell})^\top
R_{n,\ell}^{-1}
\right]
\right\}.
\end{align}

Combining this contribution with the within-cluster scatter term is
equivalent to using the identity
\begin{align}
&\sum_{j\in\Theta_n^\ell}
(Z_{n,j}-HX_{n,\ell})
(Z_{n,j}-HX_{n,\ell})^\top
\notag\\
&\quad=
S_n^\ell
+
m_{n,\ell}
(\widetilde Z_n^\ell-HX_{n,\ell})
(\widetilde Z_n^\ell-HX_{n,\ell})^\top.
\label{eq:shape-residual-decomp}
\end{align}

Combining the likelihood and prior gives
\begin{align}
&p(R_{n,\ell}|X_n,\theta_{1:n},L_{1:n},R_{1:n-1},Z_{1:n})
\notag\\
&\propto
|R_{n,\ell}|^{
-\left(
v_{n,\ell}^{\mathrm{prior}}
+m_{n,\ell}
+d+1
\right)/2}
\exp\!\left\{
-\frac{1}{2}
\Tr\!\left[
\left(
\psi_{n,\ell}^{\mathrm{prior}}
+
S_n^\ell
\right.\right.\right.
\notag\\
&\hspace{5em}
\left.\left.\left.
+
m_{n,\ell}
(\widetilde Z_n^\ell-HX_{n,\ell})
(\widetilde Z_n^\ell-HX_{n,\ell})^\top
\right)
R_{n,\ell}^{-1}
\right]
\right\}
\notag\\
&\propto
\mathcal{IW}_d\!\left(
R_{n,\ell};
v_{n,\ell}^{\mathrm{post}},
\psi_{n,\ell}^{\mathrm{post}}
\right),
\end{align}
}
with updated inverse-Wishart parameters
\begin{align}\label{eq:shape-post-scale-decomp}
v_{n,\ell}^{\mathrm{post}}
&=
v_{n,\ell}^{\mathrm{prior}}
+
m_{n,\ell}
\\\notag
\psi_{n,\ell}^{\mathrm{post}}
&=
\psi_{n,\ell}^{\mathrm{prior}}
+
S_n^\ell
+
{\color{black}
m_{n,\ell}
(\widetilde Z_n^\ell-HX_{n,\ell})
(\widetilde Z_n^\ell-HX_{n,\ell})^\top}
\end{align}

Therefore, the full conditional factorises as
\begin{align}
&p(R_n|X_n,\theta_{1:n},L_{1:n},R_{1:n-1},Z_{1:n})
\notag\\
&=
\prod_{\ell\in L_n}
\mathcal{IW}_d\!\left(
R_{n,\ell};
v_{n,\ell}^{\mathrm{post}},
\psi_{n,\ell}^{\mathrm{post}}
\right).
\label{sigma-n-shape-K}
\end{align}
Thus, the shape components can be sampled independently and in parallel across $\ell\in L_n$. If $m_{n,\ell}=0$, no measurement likelihood term depends on $R_{n,\ell}$, and its full conditional reduces to the corresponding transition or birth prior:
$p(R_{n,\ell}|X_n,\theta_{1:n},L_{1:n},R_{1:n-1},Z_{1:n})
=p(R_{n,\ell}|R_{n-1},L_n,L_{n-1})$.
{\color{black}
If $m_{n,\ell}=1$, then $S_n^\ell=0$, while the residual term in
\eqref{eq:shape-post-scale-decomp} remains. Hence, a single associated
measurement still updates the shape distribution.
}

Finally, given the sampled past
$\{\theta_{1:n-1}^{m},L_{1:n-1}^{m},R_{1:n-1}^{m}\}$ together with
$(L_n^{m},R_n)$ from this refinement step, the full conditionals of
$\theta_n$ and $X_n$ are identical in form to those in
Section~\ref{sec: Gibbs refinement step}, with the current shapes $R_n$
entering the measurement likelihoods and Kalman updates. For brevity,
we do not repeat those expressions here.

\end{document}